%% file: main.tex
\documentclass[aps,pra,twocolumn,superscriptaddress,floatfix,10pt,nofootinbib]{revtex4-2}
\usepackage[american]{babel}
\usepackage{mathpazo}
\usepackage{lmodern}
\usepackage{physics}
\usepackage{braket}
\usepackage{mathtools}
\usepackage{amsmath}
\usepackage{amssymb}
\usepackage{amsfonts}
\usepackage{amsthm}
\usepackage{bm}
\usepackage{graphicx}
\usepackage{algorithm}
\makeatletter
\expandafter\edef\csname ftype@algorithm\endcsname{\the\numexpr\c@float@type/2\relax}
\makeatother
\usepackage{algpseudocode}
\usepackage{placeins}
\usepackage{dsfont}
\usepackage{indentfirst}
\usepackage[unicode=true,bookmarks=false,breaklinks=false,pdfborder={0 0 0},backref=false,hidelinks]{hyperref}
\usepackage{bbm}
\usepackage{xspace}

\newcommand{\ie}{\emph{i.e.}\xspace}
\newcommand{\ophat}[2]{\ensuremath{\hat{#1}_{\mathrm{#2}}}\xspace}
\newcommand{\adam}{\ensuremath{\operatorname{Adam}}\xspace}
\newcommand{\egtcg}{\ensuremath{\operatorname{EGT\mbox{-}CG}}\xspace}
\newcommand{\eprk}{\ensuremath{\operatorname{EP\mbox{-}RK4}_{\mathbf{x}}}\xspace}
\newcommand{\rk}{\ensuremath{\operatorname{RK4}}\xspace}
\newcommand{\rktheta}{\ensuremath{\operatorname{RK4}_{\boldsymbol{\theta}}}\xspace}%
\newcommand{\rkx}{\ensuremath{\operatorname{RK4}_{\mathbf{x}}}\xspace}%
\newcommand{\varqrte}
{\ensuremath{\operatorname{VarQRTE}}\xspace}
\newcommand{\pvqd}{\ensuremath{\operatorname{p-\!VQD}}\xspace}
\newcommand{\identity}{\ensuremath{\mathds{1}}\xspace}
\newcommand{\mclvector}{\ensuremath{\boldsymbol{V}}\xspace}
\newcommand{\energy}{\ensuremath{\mathcal{E}}\xspace}
\newcommand{\metric}{\ensuremath{\boldsymbol{g}}\xspace}
\newcommand{\loss}{\ensuremath{\mathcal{L}}\xspace}
\newcommand{\sphere}{\ensuremath{\mathbb{S}}\xspace}
\newcommand{\veck}{\ensuremath{\mathbf{k}}\xspace}
\newcommand{\vecu}{\ensuremath{\mathbf{u}}\xspace}
\newcommand{\vecv}{\ensuremath{\mathbf{v}}\xspace}
\newcommand{\vecx}{\ensuremath{\mathbf{x}}\xspace}
\newcommand{\vecy}{\ensuremath{\mathbf{y}}\xspace}
\newcommand{\vecc}{\ensuremath{\mathbf{c}}\xspace}
\newcommand{\Rmap}{\ensuremath{\mathcal{R}}}
\newcommand{\thetabf}{\ensuremath{\boldsymbol{\theta}}\xspace}
\newcommand{\alphabf}{\ensuremath{\boldsymbol{\alpha}}\xspace}
\newcommand{\betabf}{\ensuremath{\boldsymbol{\beta}}\xspace}
\newlength{\circuitresourcetabcolsep}
\DeclareMathOperator{\Var}{Var}
\DeclarePairedDelimiter{\ceil}{\lceil}{\rceil}
\algrenewcommand\algorithmicrequire{\textbf{Input:}}
\algrenewcommand\algorithmicensure{\textbf{Output:}}
\newcommand{\TII}{\affiliation{Quantum Research Center, Technology Innovation Institute, Abu Dhabi, UAE}}
\newcommand{\LIPSIX}{\affiliation{Laboratoire d'Informatique de Paris 6, CNRS, Sorbonne Universit\'{e}, Paris, France}}

\begin{document}

\title{Long-time variational quantum simulation}

\author{Andr{\'e} J. Ferreira-Martins}
\email{andre.jfm.sci@gmail.com}
\TII
\LIPSIX

\author{Thiago O. Maciel}
\TII

\author{Renato M.~S. Farias}
\TII

\author{Giancarlo Camilo}
\TII

\author{Allan Tosta}
\TII

\author{Tobias Haug}
\TII

\author{Leandro Aolita}
\TII

\begin{abstract}
Several interesting phenomena in many-body quantum systems occur on long time scales, and designing quantum and classical algorithms that accurately capture them remains a challenge.
In this work, we present a variational, real-time simulation algorithm using a fully expressive state-preparation circuit as ansatz.
We exploit its closed-form, diagonal metric on the hypersphere of state amplitudes to use McLachlan's principle and build time-evolution equations for the amplitude vectors.
In contrast to other variational methods, our approach does not require measuring the metric tensor on quantum hardware, leaving only the Hamiltonian-dependent driving vector to be estimated, which we do from energies of auxiliary states, without ancilla qubits.
The analytical geodesics associated to our ansatz also provide a short energy correction along a great circle when energy drift is detected, providing a finer control of the evolution.
For ideal expectation values, our method reproduces the collapse and revival of self-trapped oscillations in the two-mode Bose--Hubbard model with $255$ bosons on 8 qubits and post-quench spin and double-occupancy dynamics of eight fermions on a $2 \times 4$ Fermi--Hubbard lattice on $16$ qubits.
Our simulations show that the time when the fidelity with the exact state first falls to $1/2$ exceeds that of the longest-lived of three tested baseline implementations by factors of ${\sim}10^{4}$ for bosons and ${\sim}10^{2}$ for fermions.
These results highlight the potential of an ansatz with analytical geometric properties for extending variational simulations to long times, while reducing quantum hardware costs.
\end{abstract}

\maketitle

\section{Introduction}
\label{sec:introduction}

Simulating the time evolution of quantum systems is one of the original motivations for quantum computers~\cite{Lloyd1996, Georgescu2014}.
It may unlock a better understanding of chemical reactions~\cite{Kassal2008, Reiher2017}, materials and many-body quantum systems in general~\cite{Georgescu2014, Bassman2020, Clinton2024}, as well as enable quantum solvers for large-dimensional systems of differential equations~\cite{Costa2019, Jin2024, cecile2026quantumalgorithmscomputationalfluid}.
Classical methods struggle in many of these regimes, since entanglement growth limits real-time tensor networks~\cite{Schollwoeck2011, Schuch2008} and the state vector grows exponentially with the number of qubits~\cite{Georgescu2014, Zhou2020}.
Fault-tolerant algorithms based on product formulas~\cite{Trotter1959, Lloyd1996}, truncated series~\cite{Berry2015}, or qubitization~\cite{Low2019} solve the problem with controlled error, but their long coherent circuits require error-corrected hardware.
Variational methods trade circuit size for repeated execution of shorter, parametrized circuits, with measurements and classical parameter updates, typically keeping circuit depth fixed as the simulated time increases.

Many phenomena of interest occur at long times, including dephasing and the relaxation of local observables toward stationary, often thermal, values in interacting systems~\cite{Polkovnikov2011}, the effective dimension of fragmented Hilbert spaces probed by subsystem Loschmidt echoes~\cite{karch2025probingquantummanybodydynamics}, or the collapse and revival of the population imbalance of bosons in a double well~\cite{Milburn1997, Raghavan1999}, for example.
Resolving these phenomena requires accuracy, a challenge for long-time variational simulations, since errors arising from restricting the evolution to the variational ansatz and from numerical integration can accumulate across updates~\cite{Li2017, Zoufal2023, Barison2021}.

McLachlan's variational principle~\cite{McLachlan1964} approximates Schr{\"o}dinger dynamics within a variational ansatz through an ordinary differential equation for the circuit parameters, yielding \emph{variational quantum real-time evolution} (\varqrte)~\cite{Drudis2026}, also known as \emph{variational quantum simulation} (VQS)~\cite{Li2017, Yuan2019}.
Each update requires a metric tensor (the quantum geometric tensor or a related metric) that captures the geometry of the manifold of variational states and a Hamiltonian-dependent driving vector, which together determine the projection of the Schr{\"o}dinger dynamics onto this manifold~\cite{Stokes2020, Liu2019, Meyer2021}.
Conventionally, both quantities are estimated from measurements of quantum circuits, with the driving vector playing a role analogous to the gradient in a standard variational quantum algorithm.
For variational ansatze with $M$ parameters, a dense metric contains up to $\order{M^{2}}$ entries, whose estimation generally incurs substantial measurement overhead~\cite{Straaten2021, Gacon2021}.
Approaches with structured or approximate metrics reduce this cost~\cite{Yao2022, Meyer2023, Qi2024, Fitzek2024, DellAnna2025}, while other formulations avoid or reorganize the metric~\cite{Zoufal2023, Gacon2024, Barhoumi2026}.
Approximate metrics can trade accuracy for measurement cost, and metric-free formulations can require additional optimization or measurements.

Moreover, even if one is willing to tolerate the $\order{M^{2}}$ measurement overhead of estimating it, VQS actually requires solving a linear system with it.
Small eigenvalues are expensive to resolve from sampled entries, and their errors are amplified in this solution, particularly near singularities~\cite{Gacon2023, Halla2025fisher, GomezLurbe2026}.
These small eigenvalues can lead to ill-conditioned parameter updates even when the physical state evolves smoothly, and may demand the use of regularization techniques~\cite{Straaten2021, Gacon2023}.
Noisy metric estimates can also make it harder to identify and avoid ill-conditioned coordinate representations, making coordinate changes~\cite{Absil2008, Hairer2006}
more difficult.

Here, we use the state-preparation circuits from Ref.~\cite{Farias2025} as a variational ansatz to address the measurement and coordinate problems.
This circuit is maximally expressive within a chosen Hilbert-space sector, an invariant subspace such as a fixed particle number, and uses an explicit hyperspherical parametrization of the state amplitudes.
This parametrization gives the diagonal metric of the amplitude hypersphere in closed form, eliminating the need to measure its entries, while the driving terms are obtained from $\order{M}$ auxiliary-state energies~\cite{FerreiraMartins2025}, without an ancilla or a Hadamard test.
Because the coordinates are explicit, we know where they become singular and can switch to other coordinates before such points are reached (Sec.~\ref{sec:charts}).

\begin{figure}[!tbp]
    \centering
    \includegraphics[width=\columnwidth]{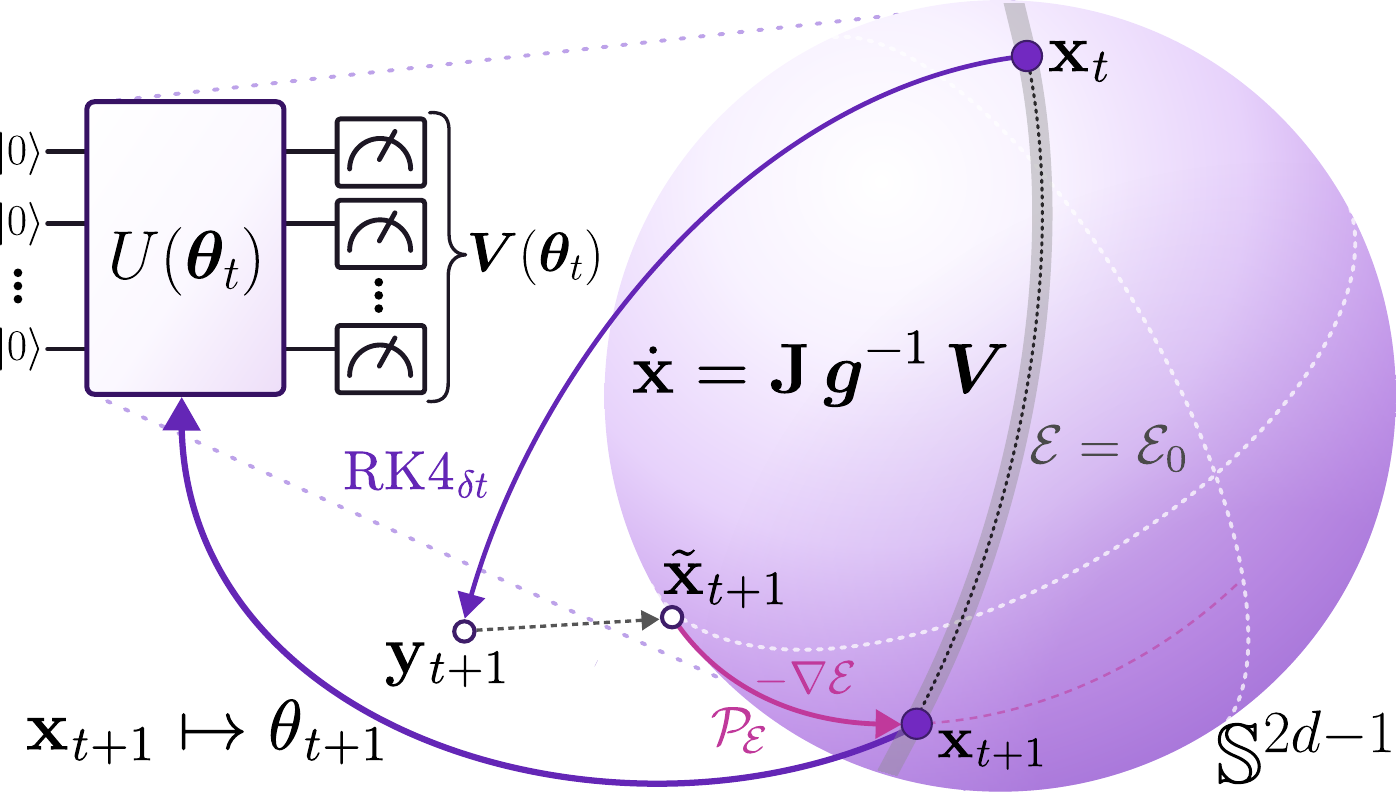}
    \caption{
    \textbf{Variational real-time evolution with an analytical round metric.}
    The state-preparation circuit $U(\thetabf_{t})$ with parameters $\thetabf_{t}$ prepares a $d$-dimensional pure state vector $\ket{\psi(\thetabf_{t})}$ (left).
    In the diagram, this state is represented by a vector $\vecx_{t}$ lying on the surface of the unit sphere $\sphere^{2d-1}$ (right).
    There, time evolution is governed by the differential equation $\dot{\vecx} = \mathbf{J} \, \metric^{-1} \, \mclvector$, where $\mathbf{J}$ is the Jacobian of the map from circuit parameters to the real coordinates, $\metric$ is the diagonal metric of the sphere, and $\mclvector = \mclvector(\thetabf_{t})$ is a gradient-like vector determined by measurements on $\ket{\psi(\thetabf_{t})}$ and on auxiliary states, normalized parameter-derivative states and their superpositions with the current state (see main text).
    One fourth-order Runge--Kutta step of size $\delta t$ (RK4$_{\delta t}$) produces a point $\vecy_{t+1}$ generally off the sphere, which can be projected back onto it
    (grey dotted arrow) via normalization, giving $\tilde\vecx_{t+1}$.
    If the energy of this state differs from the initial energy $\energy_{0}$ by more than a small tolerance, the energy correction $\mathcal{P}_{\energy}$ moves it a short, capped distance along a great circle in the direction of steepest energy change toward the states of energy $\energy_{0}$, drawn schematically as the black dotted contour, which contains the exact trajectory when the reference energy is exact.
    When expectation values are estimated from a finite number of measurement outcomes, the reference energy is itself an estimate and acceptance is statistical, so it does not certify the true energy.
    The magenta arrow shows the downhill case, and the correction moves uphill when the energy lies below $\energy_{0}$.
    The parameters $\thetabf_{t+1}$ that prepare the result $\vecx_{t+1}$ are computed classically for the next step.
    Only the energy estimates require quantum measurements, and distances and contours in the drawing are schematic.
    }
    \label{fig:varqrte_schematic}
\end{figure}

Since our state-preparation ansatz is fully expressive within
the chosen sector, the continuous-time variational evolution is exact when the Hamiltonian preserves that sector and the equations are evaluated exactly.
Assuming perfect gates and readout, the remaining errors arise from finite-step integration and finite-shot sampling.
The simple hyperspherical geometry also makes time-stepping easy to correct.
A fourth-order Runge--Kutta step on the amplitudes, driven by the measured terms, generally leaves the unit sphere, and normalization brings it back.
When the energy has drifted, a short, capped move along a great circle of the sphere then seeks to restore the initial energy within a tolerance.
We refer to this procedure as energy-projected \rk (\eprk).
This whole procedure is schematically illustrated in Figure~\ref{fig:varqrte_schematic}.

We benchmark the method on a two-mode Bose--Hubbard model with up to $255$ bosons and on a hopping quench of the Fermi--Hubbard model on an open $2 \times 4$ lattice, represented on $16$ qubits in a sector of dimension $d = 12870$.
To compare methods over long simulated times, we use the time at which fidelity to the exact state first reaches $1/2$, which we call the \emph{half-fidelity time}, $t_{1/2}$.
In the ideal-expectation numerical benchmarks, the amplitude-space integrators reach observed half-fidelity times of order $10^{5}$--$10^{6}$ dimensionless time units.
We first compare the integration schemes using ideal expectation values, then study the effects of finite-shot sampling.
With ideal expectation values, the half-fidelity times of our method exceed those of the longest-lived tested baseline by factors of about $10^{4}$ for the bosons and $10^{2}$ for the fermions.
With finite shots, the energy correction lowers the time-averaged infidelity at the two smaller shot budgets, for $1.5$--$2.3\%$ more evolution shots in the recorded runs.

This paper is organized as follows.
Section~\ref{sec:results} presents the method, benchmarks, finite-shot simulations, and circuit resources.
Section~\ref{sec:discussion} discusses the results and their implications.
Section~\ref{sec:methods} details the derivations and numerical implementation.

\section{Results}
\label{sec:results}

The main question we address is how long a variational simulation stays accurate.
We answer this by tracking when the fidelity first falls to $1/2$ (Sec.~\ref{sec:half_life}).
The first two subsections summarize the approach, the analytical metric, and the amplitude-space integrator. 
Derivations, numerical settings, and resource estimates are provided in the Methods and appendices.

\subsection{McLachlan's principle with analytical metric}
\label{sec:framework}

Let $H$ be an $n$-qubit time-independent Hamiltonian. The goal is to simulate the time evolution $\ket{\psi_{\rm exact}(t)}=e^{-itH}\ket{\psi(0)}$ of a given initial state $\ket{\psi(0)}$ for $t \in [0, \, T]$.
Instead of implementing $\ket{\psi_{\rm exact}(t)}$ directly, which may require deep circuits, \varqrte~\cite{Li2017, Yuan2019} approximates the time evolution by optimizing a parametrized quantum circuit $U(\thetabf)$, where $\thetabf \coloneq \thetabf(t) \in \mathbb{R}^{M}$.
The approximation accuracy is dictated by the expressivity of the circuit ansatz.
Here, we use the state-preparation circuits of Ref.~\cite{Farias2025}, which can express any quantum state of the form $\sum_{j=1}^{d} \, c_{j} \, \ket{b_{j}}$, with $\ell_{2}$-normalized complex amplitudes $c_{j}$, and supported on any chosen set of $d \leq 2^{n}$ computational-basis states $\ket{b_{j}}$.
This circuit uses $M = 2 \, d - 1$ parameters $\thetabf = (\alphabf, \, \betabf)$, of which the first $d - 1$ angles $\theta_{j} \coloneq \alpha_{j}$ ($j\in[d-1]$) parametrize the moduli $\abs{c_{j}}$ in hyperspherical coordinates, while the remaining $d$ angles $\theta_{d-1+j} \coloneq \beta_{j}$ ($j \in [d]$) parametrize the phases of the polar decomposition $c_{j} = \abs{c_{j}} \, e^{i\beta_{j}}$.

The circuit maps the parameter space onto the unit sphere $\sphere^{2d-1}$ of normalized $2d$-dimensional real-coordinate vectors $\vecx$, formed from the real and imaginary parts of the complex amplitudes $c_{j}$, the components of $\vecc\in\mathbb{C}^{d}$ (Fig.~\ref{fig:varqrte_schematic}). This sphere represents all pure physical states in the chosen sector, but introduces a redundancy due to the global phase. Global phase factors do not affect the physical state, but do change the point $\vecx$ on $\sphere^{2d-1}$. A non-redundant representation of physical pure states is given by the projective space $\mathbb{CP}^{d-1}=\sphere^{2d-1}/U(1)$, of real dimension $2d-2$, with its natural Fubini--Study metric~\cite{Stokes2020, Meyer2021}. Expressed in the parameters used here, the Fubini--Study metric generally has off-diagonal terms, whereas the sphere has a diagonal metric in these coordinates and closed-form geodesics. For this reason, we work with $\sphere^{2d-1}$ and fix the global-phase gauge as described below.
The hyperspherical coordinates are a local chart of this sphere, singular where amplitudes vanish (see Sec.~\ref{sec:charts}).
This sphere has an induced round metric \metric, given by the real part of the inner product of amplitude vectors, whose components are analytically computed from the circuit parameters as $g_{11}=1$, $g_{jj} = \prod_{\ell<j} \, \sin^{2}\alpha_{\ell}$ for $j\in[2,d-1]$, and $g_{jj}=\abs{c_{j-d+1}}^{2}$ for $j \in [d, \, 2d-1]$ in the computational-basis chart (Sec.~\ref{sec:charts} gives the general chart).
We write $g_{j}\equiv g_{jj}$.

The time dependence of the parameter vector $\thetabf(t)$ is fixed so that the corresponding sequence of variational states follows closely the Schr{\"o}dinger equation defined by $H$.
McLachlan's principle~\cite{McLachlan1964, Yuan2019} imposes this by minimizing, at each instant, the squared difference between $\frac{\partial}{\partial t} \ket{\psi(\thetabf)}$ and $-iH\ket{\psi(\thetabf)}$, with the global phase of the target left free.
This local least-squares condition~\cite{Yuan2019} gives rise to a system of first-order differential equations of the form (see Sec.~\ref{sec:mclachlan_methods} for details)
\begin{align}
 \metric^{\textrm{FS}} \, \dot{\thetabf} = \mclvector \, ,
 \label{eq:equation_of_motion}
\end{align}
where the pullback of the Fubini--Study metric to these parameters is
\begin{align}
    \metric^{\textrm{FS}} &= \Re\!\left\{ \braket{\partial_{j}\psi | \partial_{\ell}\psi} -  \braket{\partial_{j}\psi | \psi}\!\!\braket{\psi | \partial_{\ell}\psi}\right\} = \metric - \mathbf{a} \mathbf{a}^{\mathsf T}
    \label{eq:fubini_study}
\end{align}
with $a_{j} = i\braket{\partial_{j}\psi | \psi}$, and \mclvector is the gradient-like vector with components
\begin{align}
    V_{j} = \Im\!\left\{\bra{\partial_{j}\psi}(H-\energy_{\psi})\ket{\psi}\right\}.
    \label{eq:mclvector}
\end{align}
Here, $\partial_{j} \coloneqq \partial/\partial\theta_{j}$ and $\energy_{\psi} = \bra\psi H\ket\psi$ is the energy of the current state.
The vector $\mathbf a$ is real, $a_{j}=-\Im\braket{\partial_{j}\psi|\psi}$, because $\Re\braket{\partial_{j}\psi|\psi}=0$ for a normalized state, and $V_{j}=V^{(0)}_{j}+\energy_{\psi}a_{j}$ with the unshifted driving term $V^{(0)}_{j}=\Im\bra{\partial_{j}\psi}H\ket{\psi}$.
In general, the term $\mathbf{a}\mathbf{a}^{\mathsf T}$ in Eq.~\eqref{eq:fubini_study} adds nonzero off-diagonal elements to $\metric^{\textrm{FS}}$ in these redundant coordinates, whereas the induced round metric is diagonal.
In Sec.~\ref{sec:mclachlan_methods} we show that, because our parametrization retains the global phase, a gauge transformation can be used to select a parameter representation satisfying $\mathbf{a}^{\mathsf T} \, \dot{\thetabf} = 0$ and, as a result, $\metric^{\textrm{FS}} \, \dot{\thetabf} = \metric \, \dot{\thetabf}$.
 Hence, the induced round metric \metric suffices to implement McLachlan's principle, which is convenient since $\metric^{\textrm{FS}}$ is singular along the global-phase direction $\mathbf q=(\mathbf 0_{d-1},\mathbf 1_{d})$, whereas \metric is positive-definite and diagonal in a regular chart.
Since \metric is known analytically, \mclvector is the only quantity in Eq.~\eqref{eq:equation_of_motion} that has to be estimated on hardware, and no metric entries are measured.
Following Ref.~\cite{FerreiraMartins2025}, each component of \mclvector is a weighted sum of the energies of three states prepared with the same circuit as $\psi$: the state $\psi$ itself, the normalized derivative state $\varphi_{j} \propto \partial_{j}\psi$, and a superposition $\chi_{j}$ of the two, Eq.~\eqref{eq:normalized_auxiliary}.
Together with the known term $\energy_{\psi}a_{j}$ this gives $V_{j}$ without an ancilla qubit or a Hadamard test (Methods, Sec.~\ref{sec:V_estimation}).

Because the circuit gives an explicit map between the circuit parameters and the prepared amplitudes, Eq.~\eqref{eq:equation_of_motion} can be integrated either for $\thetabf$ or for the real coordinate vector $\vecx$, which obeys
\begin{align}
    \dot{\vecx} = \mathbf{J} \, \metric^{-1} \, \mclvector \, ,
    \label{eq:equation_of_motion_x}
\end{align}
where the real Jacobian matrix $\mathbf{J}=\partial\vecx/\partial\thetabf\in\mathbb{R}^{2d\times M}$ is known in analytic form~\cite{FerreiraMartins2025}.
We use the standard fourth-order Runge--Kutta (\rk) integrator on the parameters (\rktheta) or on the amplitudes (\rkx), and \eprk, which adds normalization and an energy projection (EP) to \rkx (Methods, Sec.~\ref{sec:integration}).

\subsection{Half-fidelity time}
\label{sec:half_life}

To compare the time scales reached by different solvers, we introduce the \emph{half-fidelity time} as the time at which the state fidelity with the exact time-evolved state reaches or falls below $50\%$ for the first time, namely,
\begin{align}\label{eq:half_life}
 t_{1/2}=\inf\left\{t\geq0:\ \vert\braket{\psi_\text{exact}(t)\vert\psi(t)}\vert^2\leq1/2\right\}.
\end{align}
Such a threshold time is useful because numerical and algorithmic errors accumulate over time and degrade every solver. The precise value of the fidelity threshold to be used is arbitrary, and we choose $1/2$ for simplicity.

Below, we compare our method against different time-integration schemes, using the same time step within each benchmark.
The state $\ket{\psi(t)}$ is time-evolved from $t=0$ to $t = T$ at discretized time steps $\delta t$ using: ($i$) a combination of \varqrte and the \eprk integrator of Sec.~\ref{sec:integration}, ($ii$) \varqrte with the fixed-chart, regularized \rktheta~integrator without energy projection, ($iii$) second-order Trotter steps, and ($iv$) \emph{projected variational quantum dynamics} (\pvqd)~\cite{Barison2021} with the \egtcg~\cite{FerreiraMartins2025} optimizer.
The optimizer settings are described in Sec.~\ref{sec:integrators}, and the corresponding loss and gradient costs are reported in App.~\ref{app:pvqd_targets}.
The observed half-fidelity times of all methods are in Table~\ref{tab:half_life} of App.~\ref{app:time_conversion}.

The simulations use dimensionless times, with the hopping set to one.
For scale only, the seconds quoted use a common hopping frequency of $100$~Hz, $\nu_{B}=J/h$ for the bosons and $\nu_{F}=t_{\rm h}/h$ for the fermions, where $h$ is Planck's constant, and all values scale inversely with that frequency (App.~\ref{app:time_conversion}).
This reference is a convention, not a calibration to a specific experiment.

\subsection{Application: Late-time dynamics of an interacting boson system}
\label{sec:numerics}
As a first application, we study the two-mode Bose--Hubbard (BH) model, also known as a bosonic Josephson junction~\cite{Raghavan1999, Links2006, Buonsante2012}, which describes a system of $N$ bosons across two modes (left and right) interacting according to the Hamiltonian
\begin{gather}
    \begin{aligned}
         H &= -J \left(\ophat{a}{L}^{\dagger}\ophat{a}{R}^{\phantom{\dagger}} + \ophat{a}{R}^{\dagger} \ophat{a}{L}^{\phantom{\dagger}}\right) + \frac{\Delta}{2} \, \left(\ophat{n}{L} - \ophat{n}{R}\right) \\
         & \,\,\,\,\,\,\, + \frac{U}{2} \, \big[\ophat{n}{L} \, (\ophat{n}{L}-1) + \ophat{n}{R} \, (\ophat{n}{R} - 1)\big].
         \label{eq:bose_hubbard}
    \end{aligned}
\end{gather}
Here, $\hat a_{\mu}^{\dagger}$ creates a boson in mode $\mu \in \{L, \, R\}$, $\hat{n}_{\mu} \coloneqq \hat{a}_{\mu}^{\dagger} \hat{a}_{\mu}^{\phantom{\dagger}}$ is the number operator in mode $\mu$, $J$ is the tunneling strength, $U$ the on-site interaction, and $\Delta$ is a left-right population bias.
For more details on the Hamiltonian and its physical properties, see App.~\ref{app:hamiltonians}.
In the following numerical demonstrations, we use an unbiased Hamiltonian ($\Delta = 0$), in which case the phase structure is governed by the dimensionless ratio $\Lambda \coloneq UN / (2J)$.
We focus on an initial state where the bosons are all in the left mode, $\ket{\psi(0)} = \ket{N, \, 0}$,
and set $\Lambda$ above a threshold value ($\Lambda>2$ in the mean-field description of this initial state, App.~\ref{app:hamiltonians}) after which the bosons do not tunnel back and forth between the modes, an effect known as \emph{self-trapping}~\cite{Raghavan1999, Milburn1997} (see App.~\ref{app:hamiltonians}).
We monitor the expectation value of different observables in the time-evolved state $\ket{\psi(t)}$:
the population imbalance $z(t) \coloneqq \braket{\hat{z}}_{\psi(t)} = \braket{\ophat{n}{L} - \ophat{n}{R}}_{\psi(t)} / N$ between the left and right modes (notice that $z(0) = 1$ for our choice of $\ket{\psi(0)}$), the normalized number fluctuation $\Var_{\psi(t)}(\hat{z}) \coloneqq \braket{\hat{z}^{2}}_{\psi(t)} - \braket{\hat{z}}_{\psi(t)}^{2}$, and the coherence $C(t) \coloneqq \braket{\ophat{a}{L}^{\dagger}\ophat{a}{R}^{\phantom{\dagger}}+\ophat{a}{R}^{\dagger} \ophat{a}{L}^{\phantom{\dagger}}}_{\psi(t)}/N$ between the modes.
The time scales and unit conventions for the measured observables are detailed in App.~\ref{app:time_conversion}.

We use the boson-to-qubit mapping of Ref.~\cite{Arseniev2024} to efficiently represent the Hamiltonian \eqref{eq:bose_hubbard} as a linear combination of $n$-qubit Pauli operators with $n = \ceil{\log_{2}(N+1)}$, which gives an exponential compression in the particle number.

\begin{figure*}[!t]
    \centering
    \includegraphics[width=\linewidth]{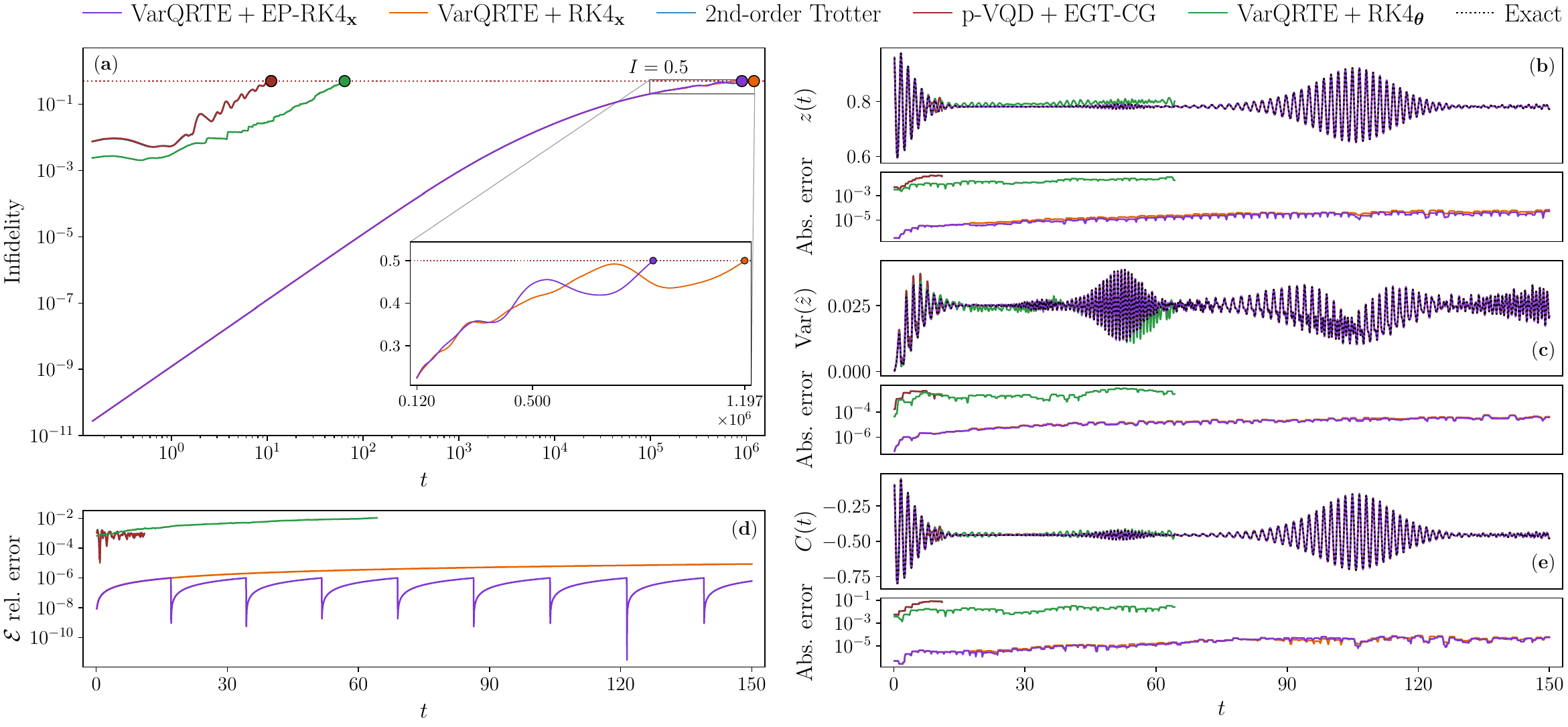}%
    \caption{
    \textbf{Self-trapped dynamics of $N=255$ bosons up to the observed half-fidelity times.}
    Two-mode Bose--Hubbard model, Eq.~\eqref{eq:bose_hubbard}, with $J=1$, $\Lambda=2.5$, and all bosons initially in the left mode, represented on $n=8$ qubits with $M=511$ parameters. Every method uses $\delta t=0.05/16$, with ideal expectation values.
    \textbf{(a)} Infidelity against exact evolution on logarithmic axes, where the exact curve ($I=0$) is not drawn. Each curve ends at the method's observed half-fidelity time, Eq.~\eqref{eq:half_life}, marked at the threshold $I=1/2$ (brown dotted), and the inset enlarges the late-time approach of \varqrte+\eprk and \varqrte+\rkx to $I=1/2$ on linear axes.
    \textbf{(b)} Population imbalance $z$, \textbf{(c)} normalized number fluctuation $\Var_{\psi(t)}(\hat z)$, and \textbf{(e)} coherence $C$ for $0\leq t\leq150$, each with its absolute error below, shown as the centred running maximum over one time unit. Exact evolution (black dotted) is drawn in (b), (c), and (e) and is overlaid by the \eprk curve within the plot resolution. \textbf{(d)} Relative energy error $|\energy_{\psi}(t)-\energy_{0}|/|\energy_{0}|$ with $\energy_{0}=635$.
    In (b)--(e) the curves of methods that reach $I=1/2$ within $t\leq150$ end there.
    Display conventions as in Sec.~\ref{sec:dynamics}.
    }
    \label{fig:n255}
\end{figure*}

Figure~\ref{fig:n255} shows that \varqrte+\eprk captures the collapse and revival of the bosonic oscillations, closely following the exact observables in panels (b), (c), and (e). Its half-fidelity time reaches $\sim10^{6}$, about four orders of magnitude beyond that of the longest-lived competing method, \rktheta. Removing the energy projection extends this time slightly, but both amplitude-space integrators reach the same long-time scale, as shown in Fig.~\ref{fig:n255}(a). At the illustrative reference hopping frequency of $100$~Hz, these times correspond to $\sim10^{3}$~s. The benefit of projection is instead evident in Fig.~\ref{fig:n255}(d): it keeps the relative energy error near $10^{-6}$ over the displayed window, roughly an order of magnitude below the unprojected result. Energy correction therefore improves conservation without necessarily extending the half-fidelity time.

\subsection{Application: Fermi--Hubbard hopping quench}
\label{sec:hubbard}

To test the method on a larger sector, we simulate the Fermi--Hubbard model~\cite{Hubbard1963} on an open $2\times4$ rectangular lattice, a two-leg ladder with four rungs, which we call the $2\times4$ lattice below.
Its $L=8$ sites hold eight fermions, four with spin up and four with spin down.
For $t\geq0$ the evolution is generated by
\begin{align}
 H_{\rm f}=-t_{\rm h}\sum_{\langle ij\rangle,\sigma}\big(\hat c^{\dagger}_{i\sigma}\hat c_{j\sigma}+{\rm h.c.}\big)+U\sum_i n_{i\uparrow}n_{i\downarrow},
 \label{eq:fh_hamiltonian}
\end{align}
with $t_{\rm h}=1$ and $U=4$, where $\hat c_{i\sigma}$ annihilates a fermion of spin $\sigma$ on site $i$ and $n_{i\sigma}=\hat c^{\dagger}_{i\sigma}\hat c_{i\sigma}$, starting from the N\'eel state, with up spins on one sublattice and down spins on the other.
This is an idealized sudden hopping quench: the hopping is switched from $t_{\rm h,i}=0$ to $t_{\rm h,f}=t_{\rm h}$ at $t=0$, while $U=4t_{\rm h,f}$ is held fixed, with no ramp and no interaction quench.
For $t<0$ the N\'eel state is a zero-double-occupancy eigenstate of $H_{\rm i}=U\sum_i n_{i\uparrow}n_{i\downarrow}$ with eigenvalue zero.
This eigenvalue is highly degenerate, so the N\'eel state is not a selected ground state, and its preparation is not simulated.
It has $\braket{H_{\rm f}}=0$ but is not an eigenstate of $H_{\rm f}$.
Fermi--Hubbard dynamics has also been simulated on quantum processors~\cite{Arute2020}.
The Jordan--Wigner transformation maps the lattice to 16 qubits~\cite{JordanWigner1928}.
The state-preparation circuit covers the sector of total particle number $N=8$, of dimension $d=12870$, with $M=25739$ parameters, and the dynamics stays in its invariant subsector $(N_\uparrow,N_\downarrow)=(4,4)$ of dimension $4900$ (App.~\ref{app:hamiltonians}).
The chart atlas of this lattice consists of the identity and eight fixed number-conserving frames (Sec.~\ref{sec:charts} and App.~\ref{app:hamiltonians}).
Here, every method uses $\delta t=0.025$.

\begin{figure*}[!t]
    \centering
    \includegraphics[width=\linewidth]{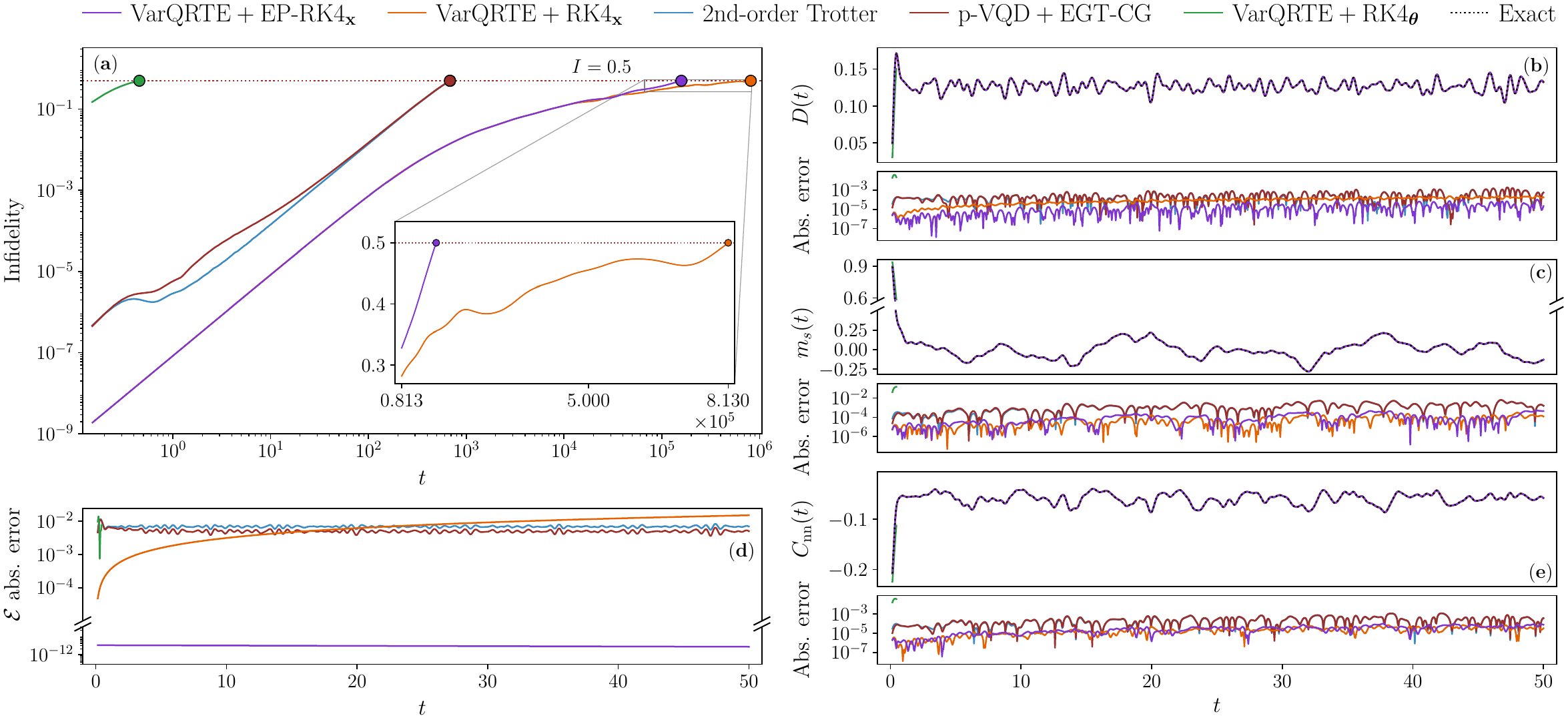}%
    \caption{
    \textbf{Hopping quench from the N\'eel state on the $2\times4$ Fermi--Hubbard lattice up to the observed half-fidelity times.}
    Eq.~\eqref{eq:fh_hamiltonian} with $t_{\rm h}=1$ and $U=4$, represented on 16 qubits in a sector of dimension $d=12870$. Every method uses $\delta t=0.025$, with ideal expectation values.
    \textbf{(a)} Infidelity against exact evolution on logarithmic axes, where the exact curve ($I=0$) is not drawn. Each curve ends at the method's observed half-fidelity time, marked at the threshold $I=1/2$ (brown dotted), and the inset enlarges the late-time approach of \varqrte+\eprk and \varqrte+\rkx on linear axes.
    \textbf{(b)} Double occupancy $D=L^{-1}\sum_i\braket{n_{i\uparrow}n_{i\downarrow}}$, \textbf{(c)} staggered magnetization $m_{s}$, and \textbf{(e)} nearest-neighbor spin correlation $C_{\rm nn}$, the bond average of $\braket{S^{z}_{i}S^{z}_{j}}$, for $0\leq t\leq50$, each with its absolute error below, with exact evolution (black dotted) overlaid by the \eprk curve within the plot resolution. \textbf{(d)} Absolute energy error $|\energy_{\psi}(t)-\energy_{0}|$, with $\energy_{0}=0$ for the N\'eel state, on a broken logarithmic axis. The vertical axis of (c) is also broken.
    In (b)--(e) the curves of methods that reach $I=1/2$ within $t\leq50$ end there.
    Display conventions as in Sec.~\ref{sec:dynamics}.
    With the illustrative scale $t_{\rm h}/h=100$~Hz of App.~\ref{app:time_conversion}, $t=10$ corresponds to about $16$~ms.
    }
    \label{fig:hubbard_quench}
\end{figure*}

Figure~\ref{fig:hubbard_quench} shows a similar separation between the amplitude-space integrators and the competing methods. The half-fidelity time of \varqrte+\eprk reaches $\sim10^{5}$, more than two orders of magnitude beyond that of the longest-lived competing method, second-order Trotter evolution. The fixed-chart \rktheta baseline fails near the start, consistent with the coordinate singularity at the initial N\'eel state. Without energy projection, the half-fidelity time is about five times longer, approaching $10^{6}$. At the illustrative $100$~Hz hopping frequency, the projected and unprojected times correspond to a few hundred seconds and $\sim10^{3}$~s, respectively. Projection nevertheless makes a large difference to energy conservation: over the displayed window, it reduces the absolute energy error from $\sim10^{-2}$ to $\sim10^{-12}$, as shown in Fig.~\ref{fig:hubbard_quench}(d). The ideal-expectation results thus separate the benefits of accurate amplitude evolution from those of energy conservation. We next examine how finite-shot sampling changes this balance in the bosonic system.

At $d=12870$, one estimate of \mclvector uses 38609 state-energy estimates.
A direct dense-metric count would instead contain $3.3\times10^{8}$ metric and vector entries, a factor of 8581 before resolving either quantity into measurement settings (Table~\ref{tab:hubbard_cost}).
This reduction in measured quantities does not remove the cost of full expressivity: the compiled state-preparation circuit for an arbitrary state in the sector contains about $2.7\times10^{6}$ CNOTs.

\subsection{Finite shot budgets}
\label{sec:finite_shots_main}

To see how sampling changes this picture, we turn to a smaller boson system, the two-mode Bose--Hubbard model of Eq.~\eqref{eq:bose_hubbard} with $N=31$ bosons on five qubits ($d=32$, $J=1$, $\Lambda=2.5$, all bosons initially in the left mode), integrated to $t=300$ with $\delta t=0.025$ and outputs every $0.05$.
Every energy is estimated from $S$ shots per qubit-wise-commuting measurement group, one of the $24$ groups of the $58$ Pauli terms of $H$~\cite{Verteletskyi2020}, and $S$ is a per-group budget, not a total.
The metric stays analytical, while the driving terms, energy checks, gradients, and observable expectation values are sampled, so each trajectory follows its own sampled path. Gate and readout errors are not included.
We compare \varqrte+\eprk with \varqrte+\rkx, the same integrator without energy correction, for ten seed-paired replicas at each of $S=10^4$, $10^5$, and $10^6$.
Both use the same shot budget $S$. The correction adds the estimate of the reference energy, one energy check per step, and, when a check fails, an energy gradient and the trial energies of the one-dimensional root search along the projection geodesic, called root trials below (Sec.~\ref{sec:integration}).
In the recorded runs these make \eprk use $2.27\%$, $1.53\%$, and $1.50\%$ more evolution shots at $S=10^{4}$, $10^{5}$, and $10^{6}$, with the diagnostic readout of observables excluded from both arms. Reusing already estimated scalar energies of the same state would lower this to $1.99\%$, $1.25\%$, and $1.22\%$. This is an accounting estimate for the same runs, not a new simulation (Sec.~\ref{sec:V_estimation} and App.~\ref{app:shot_projection_ablation}).
Accuracy is measured by the time-averaged infidelity $\bar I$, that is, the infidelity averaged over the whole window $0\leq t\leq300$, evaluated offline from the classical exact state.
We use $\bar I$ rather than $t_{1/2}$ because at $S=10^{5}$ and $10^{6}$ none of the sampled trajectories reaches $I=1/2$ within $t\leq300$, and the threshold crossing of a mean curve need not represent any individual trajectory.

\begin{figure*}[!t]
\centering
\includegraphics[width=\textwidth]{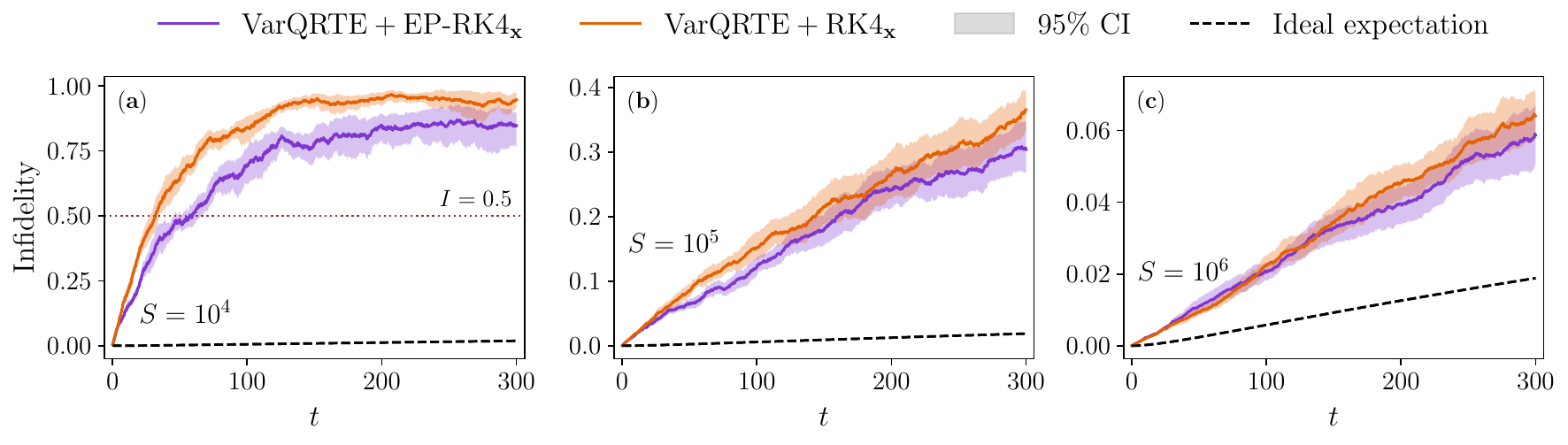}
\caption{\textbf{Energy correction under finite-statistics estimation%
.} Infidelity against exact evolution for \varqrte+\eprk and \varqrte+\rkx, with $N=31$ bosons and time up to $t=300$, and at $S=10^{4}$, $10^{5}$, and $10^{6}$ shots per measurement group in panels (a), (b), and (c). Lines are means over ten seed-paired replicas, and shades are pointwise 95\% seed-bootstrap intervals of the mean (10000 draws), not intervals over independent time points. Black dashed curves are the corresponding ideal-expectation trajectories, and the brown dotted line marks $I=1/2$. The vertical scales differ between panels. Display conventions as in Sec.~\ref{sec:dynamics}.}
\label{fig:noisy_T300_infidelity}
\label{fig:shot_projection_dynamics}
\end{figure*}
At $S=10^{4}$ the energy correction lowers the mean $\bar I$ from $0.817$ to $0.689$ (paired difference $0.128$, 95\% bootstrap interval $[0.081,0.180]$, positive for all ten seeds), and at $S=10^{5}$ from $0.200$ to $0.174$ ($0.026$, $[0.002,0.053]$, a modest difference). At $S=10^{6}$ the means are $0.031$ and $0.033$ and the difference is unresolved ($[-0.003,0.008]$) (Fig.~\ref{fig:noisy_T300_infidelity}).
With ideal expectation values the variant without correction reaches the half-fidelity threshold later (Sec.~\ref{sec:half_life}), whereas under sampling at the two smaller budgets the correction also keeps the state closer to the exact one, presumably because it limits the energy drift that sampling errors accumulate.
These are exploratory comparisons with ten replicas, three budgets, and unadjusted pointwise intervals (App.~\ref{app:shot_projection_ablation}), not a general proof of a benefit.
They indicate that the correction can improve accuracy in this tested finite-shot setting at the two smaller budgets, at the reported small additional evolution-shot cost.
We also ran a study with the energy-corrected integrator only, with 20 replicas per budget to $t=10$. It shows inverse-shot scaling of the sampling error, and its curves and the shot-scaling plot are given in App.~\ref{app:shot_scaling}.

In the tested full-metric control, estimating the full Fubini--Study metric, as is done for generic ans\"atze for which an analytical expression is unknown, adds measurement cost and, in the metric-only control of Sec.~\ref{sec:metric_control}, reduces the accuracy at every tested budget.
In this control, metric sampling is followed by quotient spectral flooring, inversion, and an analytical horizontal lift. The observed degradation therefore concerns that combined procedure and does not isolate the effect of metric noise from that of stabilization.
The perturbation analysis in App.~\ref{app:stability} separates the mechanisms without asserting a universal ranking between noise sources, for example, vector errors enter $\dot\thetabf=\metric^{-1}\mclvector$ additively, while metric errors are multiplied by $\|\dot\thetabf\|$ and can reduce the invertibility margin.
For diagonal metric errors alone, with relative weight errors $r_j$, the amplitude-velocity error is bounded by the energy standard deviation times $\max_j|r_j/(1+r_j)|$, provided the estimated weights remain positive (App.~\ref{app:stability}).

\subsection{Circuit resources}
\label{sec:hardware_requirements}

\input{tables/circuit_resource_summary.tex}

Table~\ref{tab:circuit_resource_summary} lists the depth of individual circuits for the $255$-boson benchmark of Fig.~\ref{fig:n255}, the quantity that decoherence limits.
After transpilation to single-qubit gates and CNOTs with the \texttt{Qibo} transpiler~\cite{Efthymiou2022, QiboZenodo}, the eight-qubit state-preparation circuit has $14466$ CNOTs and depth $20175$ (see Methods).
Each \varqrte circuit has the same depth because the measurement-basis change fuses into the final single-qubit layer.
A \pvqd circuit contains the state-preparation circuit, its inverse, and one product-formula layer, giving depth $54313$.
One second-order Trotter layer has depth $13969$, and each further layer adds $13968$, so direct Trotter evolution exceeds the \varqrte depth from the second layer on and reaches $6.7 \times 10^{8}$ at $t = 150$.

The shallow coherent depth of a variational calculation is paid for through repeated preparation and measurement.
Summing the depths of all executions quantifies that workload without treating it as one coherent circuit (App.~\ref{app:depth_model}).
Over $t\leq150$, the depths summed across all executions are $5.71\times10^{14}$ for \eprk and $5.70\times10^{14}$ for \rktheta.
The corresponding total for \pvqd+\egtcg is $2.0\times10^{13}$, although this trajectory does not remain accurate in this benchmark.
The accounting differs because one \pvqd loss is a compute--uncompute overlap circuit, while one \mclvector batch, that is, one estimate of \mclvector, contains $767$ auxiliary-state energies, each measured in 192 qubit-wise-commuting groups (App.~\ref{app:depth_model}).
Grouping reduces the \eprk total by a factor of 3.1 relative to measuring all Pauli terms separately.
\mclvector estimation batches contribute 99.96\% of the total.
Energy checks and eight projections account for the remainder.
This summed depth is relevant to throughput and total execution cost, not to decoherence within a single circuit.

\section{Discussion}
\label{sec:discussion}
The main result is observed long-time accuracy with ideal expectation values.
With the time step shared by all methods within each benchmark, \varqrte+\eprk keeps the fidelity with the exact state above $1/2$ about $1.4\times10^{4}$ times longer than the longest-lived competing method for $N=255$ bosons and about $232$ times longer on the $2\times4$ lattice (Table~\ref{tab:half_life}).
The internal ablation without energy correction reaches the threshold 1.34 and 5.13 times later still, while the correction bounds the energy error.
The two properties measure different things, and neither variant is more accurate at every time.
Under sampling, for $N=31$ bosons to $t=300$ with ten seed-paired replicas, the correction lowers the time-averaged infidelity clearly at $10^{4}$ and modestly at $10^{5}$ shots per group, and the difference is unresolved at $10^{6}$, for $1.5$--$2.3\%$ more evolution shots in the recorded runs, or about $1.2$--$2.0\%$ with same-state energy reuse as an accounting estimate.
Accumulated floating-point error over the longest trajectories has not been quantified separately.

For the ansatz we consider here, analytical geometry changes both the measurement problem and the numerical one.
The device supplies only the Hamiltonian-dependent driving terms, and the classical update can move between coordinate representations before a metric component vanishes.
With the same Hamiltonian, the same time step, and ideal estimates from a common estimator framework, \rk applied to the circuit parameters in the fixed computational-basis representation fails both with the regularized inverse, which uses the unshifted driving terms $\mclvector^{(0)}$, and with unregularized diagonal division of the shifted \mclvector. Choosing an admissible chart at each step, and then at each stage, improves the accuracy (App.~\ref{app:ladder}), consistent with coordinate ill-conditioning. The unregularized diagonal division is evaluated at a singular initial state and is not a well-defined exact-inverse control, so these results show the benefit of chart selection in this benchmark rather than prove a coordinate cause for all parameter-space integrators.
This result does not imply that every ill-conditioned variational metric is merely a coordinate artifact.
It indicates, more narrowly, that coordinate singularities can be a leading source of instability and should be separated from sampling error and genuine loss of expressivity. For \eprk, the tested sequence attributes the avoidance of the early failure to chart selection rather than to the energy projection, while the projection controls the energy and seems to be useful when shot noise is present.

Removing metric measurements still leaves a substantial energy-estimation cost.
An estimate of \mclvector requires $3d-1$ state-energy estimates, and in the EP-only study to $t=10$ (App.~\ref{app:shot_scaling}), the sampling and integration contributions become comparable near $10^7$ shots per measurement group: at that budget, one trajectory to $t=10$ uses $3.7\times 10^{13}$ shots.
Hamiltonian grouping and nonuniform shot allocation are therefore natural targets for improvement.
The metric-only control of Sec.~\ref{sec:metric_control} shows the practical side: even with an exact \mclvector, the sampled and spectrally floored full-metric procedure gives larger trajectory errors and, at the smallest budget, defeats the energy correction.
For Hamiltonians with a large spectral width $W$, the explicit \rk step rule imposes a second cost, because it fixes the time step. The scalar stability interval $|\delta t\,\omega|\leq2\sqrt2$ motivates this rule but does not guarantee stability of nonlinear or sampled dynamics. It selects a step eight times smaller for $255$ bosons ($W=624$) than for 31 bosons ($W=75.3$).

These results place the method within the usual tradeoff of variational quantum simulation.
A sufficiently expressive ansatz reduces approximation error but increases state-preparation, measurement, and classical costs.
Here, full expressivity removes the ansatz error and exposes the integration and sampling errors, but it also requires the classical algorithm to store all $d$ complex amplitudes and the circuit to prepare an arbitrary state in the chosen sector.
The resource estimates further assume ideal gates and exclude routing, device noise, and mitigation.
Accordingly, the present benchmarks are not a quantum-advantage claim.
They are a controlled accounting of how far analytical geometry can reduce the overhead of McLachlan dynamics when the relevant sector and a suitable state-preparation circuit are known.

Within that scope and under this estimator-level accounting, the number of Hamiltonian-dependent estimator calls (state-energy estimates) is within a constant factor of the parameter count.
Our construction uses $M=2d-1$ parameters and $3d-1$ state-energy estimates per estimate of \mclvector (Sec.~\ref{sec:V_estimation}), without measuring a dense metric.
This comparison concerns estimator calls and energy estimates, not distinct measurement settings, total shots, or a rigorous measurement lower bound.
The comparison with \pvqd serves as a baseline rather than as the focus of the method: its product-formula target and per-step optimization introduce different errors and resource costs.
The practical niche considered here is controlled dynamics in a known invariant sector, especially when coherent depth is limited and the metric can be evaluated analytically.

The main open question is how much of this recipe survives for scalable structured ans\"atze.
Such circuits no longer provide the full amplitude vector, and their McLachlan tangent generally approximates rather than reproduces Schr{\"o}dinger evolution.
Amplitude-space \rk is then unavailable in its present form.
Even so, an $\order{M}$ structured metric, explicit management of coordinate singularities, auxiliary-state estimators, and projection of conserved quantities can be studied without full expressivity.

\section{Methods}
\label{sec:methods}

This section collects the derivations and numerical settings behind the results: why the round metric can replace the Fubini--Study metric (Sec.~\ref{sec:mclachlan_methods}), the integrators and the energy projection (Sec.~\ref{sec:integration}), the estimators of $\mclvector$ and of the energy gradient (Sec.~\ref{sec:V_estimation}), the chart atlas (Sec.~\ref{sec:charts}), the finite-shot protocol, the circuit compilation, and the error measures. The comparison methods are specified in App.~\ref{sec:integrators}.

\subsection{Proof that the induced round metric suffices}
\label{sec:mclachlan_methods}

Here we show that the induced round metric on $\sphere^{2d-1}$ can be used in place of the Fubini--Study metric to implement McLachlan's variational principle.

First, let us define the vector $\mathbf{q} \coloneqq (\mathbf{0}_{d-1}, \, \mathbf{1}_{d})^{T}$, with $\mathbf{0}_{k}$ ($\mathbf{1}_{k}$) being the all-zeros (all-ones) $k$-dimensional vector.
Moreover, notice that for our circuit ansatz, the vector $\mathbf{a}$ in Eq.~\eqref{eq:fubini_study} has the form $\mathbf{a} = (\mathbf{0}_{d-1}, \, \mathbf{p}_d)^{T} = \metric \, \mathbf{q}$, with the probability vector $\mathbf{p}_d=(\abs{c_{1}}^{2},\ldots,\abs{c_{d}}^{2})$ in the computational-basis chart, and $\abs{\psi_{j}}^{2}$ in a general chart, and, in particular, satisfies $\mathbf{a}^{\mathsf T} \, \mathbf{q} = 1$.
Consequently, it follows from the definition of $\metric^{\textrm{FS}}$ in Eq.~\eqref{eq:fubini_study} that
\begin{align}
    \metric^{\textrm{FS}} \, \mathbf{q} = \metric \, \mathbf{q} - \mathbf{a} \, \mathbf{a}^{\mathsf T} \, \mathbf{q} = 0 \, .
    \label{eq:g_q}
\end{align}
As a result, Eq.~\eqref{eq:equation_of_motion} is invariant under the \lq\lq gauge transformation\rq\rq~$\dot{\thetabf}_{\textrm{tr}} = \dot{\thetabf} + \omega \, \mathbf{q}$ for any real-valued $\omega(t)$, \ie,
\begin{align}
    \metric^{\textrm{FS}} \, \dot{\thetabf}_{\textrm{tr}} = \metric^{\textrm{FS}} \, \dot{\thetabf} + \omega \, \metric^{\textrm{FS}} \, \mathbf{q} = \metric^{\textrm{FS}} \, \dot{\thetabf} = \mclvector \, .
     \label{eq:translation}
\end{align}
This means that if $\dot{\thetabf}$ solves the McLachlan's principle, then so does $\dot{\thetabf}_{\textrm{tr}}$.
Since Eq.~\eqref{eq:translation} holds for any such $\omega$, one can, without loss of generality, choose $\omega = -\mathbf{a}^{\mathsf T} \, \dot{\thetabf}$ such that
\begin{align}
    \mathbf{a}^{\mathsf T} \, \dot{\thetabf}_{\textrm{tr}} = \mathbf{a}^{\mathsf T} \, \dot{\thetabf} + \omega \, \mathbf{a}^{\mathsf T} \, \mathbf{q} = 0 \, .
    \label{eq:adag_theta}
\end{align}
Then, by combining Eqs.~\eqref{eq:translation}-\eqref{eq:adag_theta}, we have
\begin{align}
  \mclvector = \metric^{\textrm{FS}} \, \dot{\thetabf}_{\textrm{tr}} = (\metric -\mathbf{a}\mathbf{a}^{\mathsf T}) \dot{\thetabf}_{\textrm{tr}} = \metric \, \dot{\thetabf}_{\textrm{tr}} \, .
\end{align}
For practical purposes, therefore, solving the McLachlan equation \eqref{eq:equation_of_motion} with $\metric^{\text{FS}}$ replaced by the sphere metric $\metric$ corresponds to the particular gauge fixing above.
The two metrics nevertheless remain different matrices: only their action on horizontal $\dot\thetabf$ coincides. Conversely, since $\mathbf q^{\mathsf T}\mclvector=0$, the solution $\metric^{-1}\mclvector$ satisfies $\mathbf a^{\mathsf T}\metric^{-1}\mclvector=\mathbf q^{\mathsf T}\mclvector=0$ and is therefore this horizontal representative. Since $\vecc^{\dagger}\dot{\vecc}=i\,\mathbf{a}^{\mathsf T}\dot{\thetabf}$, this is the condition $\braket{\psi|\dot{\psi}}=0$. This fixes the global phase along each ideal trajectory once the initial phase is chosen, not globally for every state. These statements concern the exact driving vector. Sampled estimates of \mclvector need not satisfy $\mathbf{q}^{\mathsf T}\mclvector=0$ exactly.

\subsection{Numerical integrators}
\label{sec:integration}
\label{sec:eprk_methods}%

Standard \varqrte integrates Eq.~\eqref{eq:equation_of_motion} for the circuit parameters $\thetabf$.
Here our choice of circuit ansatz allows integrating directly Eq.~\eqref{eq:equation_of_motion_x} for the real coordinate vector $\vecx$ of the prepared state.
For the fully expressive state-preparation circuit used here, in a regular coordinate chart, and with the gauge fixing described in Sec.~\ref{sec:framework}, the $\thetabf$- and $\vecx$-based equations describe the same continuous evolution, although their finite \rk updates differ and a priori neither guarantees higher accuracy.
We find using amplitudes more convenient because the four stages of an \rk step (see below) are vectors in a single basis, so each stage can be evaluated in its own admissible chart without converting between angle coordinates, and normalization and energy correction become simple operations on the unit sphere.

In our \eprk implementation, states are stored and updated as complex amplitude vectors $\vecc$. We write the geometric equations and the algorithms below in the equivalent real coordinates $\vecx=\Rmap(\vecc)=(\Re\vecc,\Im\vecc)^{\mathsf T}$, with inverse $\vecc=\Rmap^{-1}(\vecx)$. The map $\Rmap$ preserves norms and real inner products, $\Rmap(\mathbf p)^{\mathsf T}\Rmap(\mathbf r)=\Re(\mathbf p^{\dagger}\mathbf r)$, and is applied column by column to complex derivative arrays. Hamiltonians, chart unitaries, overlaps, and fidelities always act on $\vecc$.

Writing $\rkx(\vecx_{n};\delta t)$ for one unnormalized \rk step on the amplitudes, with the stage evaluation and rescaling described below, a step from the normalized $\vecx_{n}$ reads

\begin{align}
\vecx_{n+1}=\mathcal{P}_{\energy}\!\left[\frac{\vecy_{n+1}}{\norm{\vecy_{n+1}}}\right]\ , \
\vecy_{n+1}=\rkx(\vecx_{n};\delta t)\ ,
\label{eq:state_rk4}
\end{align}

where $\rkx(\vecx_{n};\delta t)=\vecx_{n}+\frac{\delta t}{6}\left(\veck_1+2\veck_2+2\veck_3+\veck_4\right)$ is the usual \rk step, with $\veck_i=\norm{\mathbf z_i}\,\mathbf{J}_i\,\metric_i^{-1}\mclvector_i$ with $\mathbf z_1=\vecx_{n}$, $\mathbf z_2=\vecx_{n}+\tfrac{\delta t}{2}\veck_1$, $\mathbf z_3=\vecx_{n}+\tfrac{\delta t}{2}\veck_2$, and $\mathbf z_4=\vecx_{n}+\delta t\,\veck_3$, and $\mathcal{P}_{\energy}$ is the energy projection described below.
Since only normalized states can be prepared, $\mathbf{J}_i$, $\metric_i$, and $\mclvector_i$ are all evaluated at the normalized vector $\mathbf z_i/\norm{\mathbf z_i}$,
while the factor $\norm{\mathbf z_i}$ in $\veck_i$ later rescales the result back to $\mathbf z_i$. This normalization
preserves the fourth-order accuracy of the underlying step for a smooth deterministic $\mclvector$~
\cite{Hairer2006}.

Algorithm~\ref{alg:eprk} summarizes one step.
Each of the four \rk stages evaluates \mclvector, and hence $\dot\vecx$, on its own stage state, represented in its own admissible chart (Sec.~\ref{sec:charts}), from $3d-1$ measured energies (Sec.~\ref{sec:V_estimation}).
The ideal horizontal Schr{\"o}dinger velocity $\dot\vecx=\Rmap\big(-i[H-\energy_\vecx]\vecc\big)$, with $\vecc=\Rmap^{-1}(\vecx)$ and the energy $\energy_\vecx=\vecc^{\dagger} H\vecc/\vecc^{\dagger}\vecc$, is multiplied by $\lambda$ when $\vecx$ is replaced by $\lambda\vecx$ for every $\lambda>0$, because $\energy_\vecx$ does not change when $\vecx$ is rescaled.
We therefore evaluate $\dot\vecx$ on the normalized stage state and multiply it by the norm of the stage vector, which is known classically, so that the step is the textbook \rk step for the horizontal velocity even when the chart changes between stages.
Appendix~\ref{app:eprk_details} gives the stage formulas, the projection equations, all settings, and a convergence check that confirms fourth order.

Even though continuous evolution under a time-independent $H$ conserves energy, a finite \rk step does not.
The normalized step result $\tilde\vecx_{n+1} = \vecy_{n+1}/\norm{\vecy_{n+1}}$ is therefore checked against $\energy_{0}$ with tolerance $\tau_{\energy}=10^{-6}\max(1,|\energy_{0}|)$, where $\energy_{0}$ is the exact initial energy in ideal-expectation runs and one measured estimate in sampled runs.
If the check fails, $\mathcal{P}_{\energy}$ measures the energy gradient, Eq.~\eqref{eq:energy_gradient_estimator}, in the chart of $\tilde\vecx_{n+1}$ and maps it to the gradient on the sphere, whose direction $\hat{\mathbf n}$ defines the great circle $\cos s\,\tilde\vecx_{n+1}+\sin s\,\hat{\mathbf n}$, followed uphill or downhill as needed.
This geodesic is given in closed form by the exponential map of the sphere, the same map on which \egtcg moves~\cite{FerreiraMartins2025}, but no optimizer is involved: a one-dimensional bracketed root search in the arc length $s$, restricted to a prescribed displacement, with one boundary probe, at most 12 trial energies, and no derivative circuits, seeks a state within the energy tolerance (App.~\ref{app:eprk_details}), following the projection approach for conserved quantities~\cite{Hairer2006}.
The projection moves the state along a single gradient geodesic. In ideal-expectation runs an accepted state has the energy $\energy_{0}$ within the tolerance. In sampled runs acceptance is statistical (Sec.~\ref{sec:shots_methods}) and does not certify the true energy. In both cases the corrected state is in general not the state of energy $\energy_{0}$ closest to $\tilde\vecx_{n+1}$, which would require a constrained optimization.
If the search fails, the normalized, uncorrected step is retained and the failure is recorded, without retries or step changes.
The fourth-order statement for normalization does not establish the same convergence order for this thresholded correction or for sampled driving terms.

In chart $c$ (Sec.~\ref{sec:charts}) the prepared complex coefficients are $\vecc=U_c\boldsymbol\psi(\thetabf)$, with chart-local coefficients $\boldsymbol\psi=U_c^{\dagger}\vecc$ and $\vecx=\Rmap(\vecc)$, so that $\mathbf{J}=\Rmap(U_c\mathsf D_c)$, with the fixed chart unitary $U_c$ and the complex Jacobian $\mathsf D_c=\partial\boldsymbol\psi/\partial\thetabf$ of the circuit, and $\metric_c=\mathbf J^{\mathsf T}\mathbf J=\Re(\mathsf D_c^{\dagger}\mathsf D_c)$ is the round metric of that chart. For a real vector $\vecx\neq0$, $\energy(\vecx)=\vecc^{\dagger}H\vecc/\vecc^{\dagger}\vecc$ with $\vecc=\Rmap^{-1}(\vecx)$.

\begin{algorithm}[!t]
\caption{One \eprk step}
\label{alg:eprk}
\begin{algorithmic}[1]
\Require Normalized real coordinates $\vecx_{n}\in\sphere^{2d-1}$, step $\delta t$,
reference energy $\energy_{0}$, tolerance $\tau_{\energy}$, chart atlas $\{U_c\}$
\Ensure Normalized real coordinates $\vecx_{n+1}$
\For{$i=1,\ldots,4$}
  \State Form $\mathbf z_i$ from $\vecx_{n}$ and $\veck_1,\ldots,\veck_{i-1}$
  \State Represent $\Rmap^{-1}(\mathbf z_i/\|\mathbf z_i\|)$ in its admissible chart and measure the $3d-1$ energies of its estimate of $\mclvector$
  \State $\veck_i\gets\|\mathbf z_i\|\,\Rmap\big(U_c\mathsf D_c\,\metric_c^{-1}\mclvector\big)$ \Comment{$\dot\vecx$ of Eq.~\eqref{eq:equation_of_motion_x}}
\EndFor
\State $\tilde\vecx\gets$ normalized $\vecx_{n}+\tfrac{\delta t}6(\veck_1+2\veck_{2}+2\veck_3+\veck_4)$
\State Measure $\energy(\tilde\vecx)$. \textbf{If} $|\energy(\tilde\vecx)-\energy_{0}|\leq\tau_{\energy}$ (statistical test of Sec.~\ref{sec:shots_methods} in sampled runs) \textbf{return} $\tilde\vecx$
\State Measure $\nabla_{\thetabf}\energy$ at $\tilde\vecx$ and search the gradient geodesic toward the reference energy $\energy_{0}$, with the sampled reference and statistical acceptance in sampled runs
\State \Return the projected state, or $\tilde\vecx$ if the search fails
\end{algorithmic}
\end{algorithm}

Our parameter-space baseline, \rktheta, instead applies \rk in a fixed computational-basis representation, without coordinate changes or energy correction.
A regularized inverse handles the vanishing metric weights that occur, in particular, at the computational-basis initial states used here.
It uses the unshifted driving terms $\mclvector^{(0)}$ with the regularized inverse of App.~\ref{sec:integrators}.
This is the specific baseline used in our comparisons. Parameter-space integrators can also incorporate coordinate changes, as in the chart-fixed variant of App.~\ref{app:ladder}, which represents the state in an admissible chart at the start of every step.
In \eprk, stagewise chart changes and the corresponding Hamiltonian rotations allow us to use the analytical inverse whenever an admissible parametrization is available.
Both implementations require four driving-term evaluations per step.
The energy-correction procedure additionally requires one energy estimate per step and, when triggered, one energy-gradient evaluation and a few further energy estimates.

All methods within a given benchmark use the same time step.
For the linear oscillatory test equation $\dot y=i\omega y$, the \rk stability interval is $|\delta t\,\omega|\leq2\sqrt{2}$.
The frequencies of the ideal horizontal velocity are differences $\epsilon_k-\energy_\vecx$ between eigenvalues $\epsilon_k$ of $H$ and the current energy, bounded in magnitude by the spectral width $W=\epsilon_{\max}-\epsilon_{\min}$ of $H$ in the represented sector.
We therefore choose $\delta t=0.05/k$, where $k$ is the smallest positive integer satisfying $\delta t\,W\leq2$. This motivates the choice of step size but does not guarantee stability for nonlinear or sampled dynamics.
For 31 bosons, $W=75.3$ gives $\delta t=0.025$, which we retain for the narrower spectrum of the $2\times4$ Fermi--Hubbard lattice ($\delta t\,W\approx0.65$). For $255$ bosons, $W=624$ gives $\delta t=0.05/16=0.003125$.
In this testbed we compute $W$ classically by diagonalizing $H$ in the sector. On hardware, any upper bound on $W$ serves instead, for example, $W\leq2\sum_{r}|h_{r}|$ for $H=h_{0}\identity+\sum_{r}h_{r}P_{r}$, at the price of a smaller step.

\subsection{Vector and energy-gradient estimators}
\label{sec:V_estimation}

Following Ref.~\cite{FerreiraMartins2025}, where these estimators are derived in detail, we obtain \mclvector and the energy gradient from the energies of auxiliary states prepared with the state-preparation circuit.

For a coordinate with $g_{j}>0$, let $\ket{\varphi_{j}}=\ket{\partial_{j}\psi}/\sqrt{g_{j}}$, which satisfies $\Re\braket{\psi|\varphi_{j}}=0$ because the state is normalized, as follows from differentiating $\braket{\psi|\psi}=1$. The orthogonality of the coordinates, $\Re\braket{\partial_j\psi|\partial_k\psi}=0$ for $j\neq k$, is a different property, which makes \metric diagonal.
The auxiliary state

\begin{align}
 \ket{\chi_{j}}&=\frac{\ket\psi+s_{j}i\ket{\varphi_{j}}}{\sqrt{2\kappa_{j}}},
 &\kappa_{j}&=1-s_{j}\Im\braket{\psi|\varphi_{j}},
 \label{eq:normalized_auxiliary}
\end{align}

uses the sign $s_{j}=\pm1$ that maximizes the analytically known $\kappa_{j}$, so that $\kappa_{j}\geq1$, and expanding its energy gives
\begin{align}
 V_{j}^{(0)}=\frac{s_{j}\sqrt{g_{j}}}{2}
 \left(2\kappa_{j}\energy_{\chi_{j}}-\energy_{\varphi_{j}}-\energy_{\psi}\right),
 \label{eq:gradient_hardware}
\end{align}
to which we add $\energy_{\psi} {a_{j}}$ to obtain $V_{j}$ (Sec.~\ref{sec:framework}).
For a phase angle, $\ket{\varphi_{j}}$ is a computational-basis state up to a phase, and $\energy_{\varphi_{j}}$ is a known diagonal matrix element.
One estimate of \mclvector therefore needs $1+(2d-1)+(d-1)=3d-1$ state energies, 95 for 31 bosons, or 2280 grouped settings per vector with 24 measurement groups.
The energy projection additionally needs the coordinate gradient of the energy. With $\ket{\xi_{j}}=(\ket\psi+\ket{\varphi_{j}})/\sqrt2$, it reads
\begin{equation}
(\nabla_{\thetabf}\energy)_{j}=2\Re\bra{\partial_{j}\psi}H\ket\psi
 =\sqrt{g_{j}}\left(2\energy_{\xi_{j}}-\energy_{\psi}-\energy_{\varphi_{j}}\right),
 \label{eq:energy_gradient_estimator}
\end{equation}
and is estimated as its own batch of $3d-1$ energies at the normalized step result $\tilde\vecx_{n+1}$.

Eqs.~\eqref{eq:gradient_hardware} and~\eqref{eq:energy_gradient_estimator} use the same energy functions $\energy_{\psi}$ and $\energy_{\varphi_{j}}$, but their values coincide only when both are evaluated at the same state and in the same chart.
In \eprk the four \mclvector batches of a step are evaluated at the stage states $\mathbf z_i/\norm{\mathbf z_i}$, whereas the energy gradient is evaluated at $\tilde\vecx_{n+1}$, so the auxiliary energies of the two kinds of batches belong to different states and cannot be shared.
The \rk step does not reuse its last stage either, because the first stage of the next step is evaluated at the new state.
Scalar energies of the same physical state do not depend on the chart and can be reused: the energy check of $\tilde\vecx_{n+1}$ can serve as $\energy_{\psi}$ of the gradient batch, and the accepted energy of $\vecx_{n+1}$, from the check or from the last root trial, can serve as $\energy_{\psi}$ of the first \mclvector batch of the next step.
The recorded runs estimate these energies separately, and App.~\ref{app:shot_projection_ablation} gives the accounting effect of the reuse.
Because a reused estimate is selected by the acceptance test, reuse can introduce conditional bias and correlations, and it was not simulated.
The reported resource counts include the independently sampled gradient, the energy check of every step, and the root-trial energies.

For one representative grouped setting of the $N=31$ Hamiltonian, the auxiliary-state circuit needs one qubit fewer than an ancilla-assisted Hadamard test, 4.64 times lower depth, and 4.85 times fewer CNOTs (App.~\ref{app:estimator_comparison}).

\subsection{Chart atlas}
\label{sec:charts}

Let $\boldsymbol{\psi}(\thetabf)$ denote the complex chart-local coefficient vector prepared by the circuit, with the hyperspherical parametrization of Sec.~\ref{sec:framework}.
These coordinates are singular wherever an amplitude vanishes, because its phase is then undefined, and a modulus angle $\alpha_{j}$ is undefined wherever all amplitudes from the $j$th on vanish.
Consequently, the corresponding metric entries $g_{\beta_{j}}=|\psi_{j}|^{2}$ and $g_{\alpha_{j}}=\sum_{\ell\geq j}|\psi_{\ell}|^{2}$ vanish there.
A chart moves these singularities by a change of basis: in chart $c$ we represent the state as $\vecc=U_c\boldsymbol{\psi}(\thetabf)$ with a fixed unitary $U_c$, obtaining $\boldsymbol\psi=U_c^{\dagger}\Rmap^{-1}(\vecx)$ for a given real vector $\vecx$, so that a state with vanishing amplitudes, such as a computational-basis state, has in general none in the rotated basis.
On the device, the circuit prepares $\boldsymbol{\psi}(\thetabf)$ and all energies are measured for the rotated Hamiltonian $H_c=U_c^{\dagger} HU_c$, since $\vecc^{\dagger}H\vecc=\boldsymbol{\psi}^{\dagger}H_c\boldsymbol{\psi}$.
Each chart change is a discrete reset of coordinates by a fixed unitary between estimates of \mclvector, not a continuously rotating frame, so no connection term enters: the coordinates change, while the physical state and $\dot\vecx$ do not. Equivalently, one can prepare $U_{c}\boldsymbol{\psi}(\thetabf)$ and measure $H$.
For the Bose--Hubbard register ($d=2^{n}$), the atlas contains the identity, the layers $(\bigotimes_{q}Z_q^{a_q})\mathsf H^{\otimes n}$ for every binary mask $\mathbf a\in\{0,1\}^{n}$, which selects the qubits on which $Z$ acts, and $(\bigotimes_{q}S_q^{a_q})\mathsf H^{\otimes n}$ for nonzero masks, where $\mathsf H$ is the Hadamard gate and $S=\operatorname{diag}(1,i)$.
These are layers of single-qubit Clifford gates, so $H_c$ is again a sum of the same number of Pauli strings, measured in the same number of groups.

The Fermi--Hubbard atlas uses the identity and eight number-conserving frames (App.~\ref{app:hamiltonians}).
Their rotated Hamiltonians $H_c$ are in general dense many-body operators, but their energies can be measured without expanding $H_c$ in Pauli strings: one prepares the state in chart coordinates, applies the circuit of $U_c$, and measures the bare Hamiltonian $H$ in its number-conserving groups, since $\bra{\boldsymbol\psi}H_c\ket{\boldsymbol\psi}=\bra{\boldsymbol\psi}U_c^{\dagger}HU_c\ket{\boldsymbol\psi}$.
For the 16 modes of the $2\times4$ lattice, each frame consists of 240 Givens rotations between neighboring modes and 120 two-mode phase factors.
These are counts of factors, not of native gates, and the pair phases also act on nonneighboring modes, which adds routing cost.
The Fermi--Hubbard benchmarks of this work use ideal expectation values computed classically on the rotated amplitudes, no Fermi--Hubbard finite-shot study was run, and we have not benchmarked the gate or measurement cost of these frames.
The 38609 energies and the ratio 8581 of Sec.~\ref{sec:hubbard} therefore count expectation values, not measurement settings, shots, or gates.
We call a chart admissible when $\min_{j}g_{j}\geq10^{-10}$ and $\max_{j}g_{j}/\min_{j}g_{j}\leq10^{10}$. These thresholds are practical numerical safeguards. They exclude charts with very small weights or a very large dynamic range while leaving charts available, and other choices are possible. We did not test the sensitivity of the results to them systematically.
Whenever a state is represented, we choose the admissible chart with the largest minimum metric weight $\min_{j}g_{j}$, breaking ties by the smaller condition number $\max_{j}g_{j}/\min_{j}g_{j}$ and then by the atlas order.
If no chart is admissible, the evaluation fails, and small metric entries are never replaced by a floor.

\subsection{Finite-shot protocol}
\label{sec:shots_methods}

For $N=31$ bosons, the 58 Pauli terms of the five-qubit Hamiltonian form 24 qubit-wise-commuting groups~\cite{Verteletskyi2020}, and every prepared state is measured with $S$ shots in each group, whose sampled bit strings estimate all Pauli terms of the group at once, as on hardware.
We sample the auxiliary-state energies, the reference energy $\widehat\energy_{0}$, the energy check of every step, every gradient and root-trial energy, and the observables at every output time, whereas the metric, the Jacobian, and the chart choice are computed analytically from the circuit parameters.
Thus every expectation value used by the feedback loop is sampled. We model ideal state preparation and measurement probabilities with finite-shot sampling. State-preparation, gate, decoherence, and readout errors are not included.
Independent random streams supply the vector, the projection, and the readout, and replica $r$ uses the same seed at every budget.
An energy check with estimate $\widehat\energy$ and standard error $\sigma_E$ passes when $\abs{\widehat{\energy}-\widehat{\energy}_{0}} \leq\max[\tau_{\energy},2(\sigma_E^{2}+\sigma_{0}^{2})^{1/2}]$, where $\sigma_{0}$ is the standard error of $\widehat\energy_{0}$.
This rule accepts differences that cannot be resolved at the $2\sigma$ level and therefore does not certify conservation.
When the check fails, the bracketed root search along the projection geodesic (App.~\ref{app:eprk_details}) accepts a secant proposal only if it lies within the central 80\% of the current bracket, between 10\% and 90\% of its length, and otherwise bisects the bracket.
With noisy residuals, a secant proposal can approach one end of the bracket and stall there, whereas this safeguard shrinks the bracket by at least $10\%$ per trial.
Infidelities are computed offline from the stored states.

\subsection{Circuit compilation and depth model}
\label{sec:compilation_methods}

All circuits are compiled to $\{U_3, \, \mathrm{CNOT}\}$ with the \texttt{Unroller} of \texttt{Qibo}~\cite{Efthymiou2022}, which decomposes multi-controlled rotations with the linear-depth constructions of da Silva and Park~\cite{daSilva2022} and Vale \emph{et al.}~\cite{Vale2024}.
We verified the transpilation of every lowered circuit with at most 12 qubits by comparing the state it prepares with that of the original circuit, and all fidelities were at least $1-10^{-12}$ (App.~\ref{app:depth_model}).
Depth counts each maximal run of single-qubit gates on a qubit as one layer, since such a run fuses into one $U_3$ gate.
The summed depth over all executions is $D_{\rm acc}(t)=\sum_aK_a(t)D_a$, where task $a$ (\mclvector batch, energy gradient, or scalar energy) is called $K_a$ times and $D_a$ is the summed depth of its circuits (details in App.~\ref{app:depth_model}).
Each \varqrte circuit prepares one state and measures one qubit-wise-commuting group of $H$, as in the finite-shot protocol, and the \pvqd tasks are its loss and gradient calls, each made of compute--uncompute overlap circuits.

\subsection{Reference dynamics and error measures}
\label{sec:dynamics}

Exact references are evaluated in the represented sectors, by one spectral decomposition for the Bose--Hubbard sectors and by the sparse matrix exponential for the Fermi--Hubbard lattice.
The state error is the infidelity $I(t)$.
The plotted energy error is the relative drift $|\energy_{\psi(t)}-\energy_{\psi(0)}|/|\energy_{\psi(0)}|$ when the exact initial energy is nonzero, and the absolute drift $|\energy_{\psi(t)}-\energy_{\psi(0)}|$ for the zero-energy N\'eel state of the Fermi--Hubbard lattice.
Energy tolerances and the tabulated maximum drifts are absolute.
For an observable $O(t)$ we report the absolute error $|O(t)-O_{\rm ex}(t)|$, which stays finite near zero crossings.
All Bose--Hubbard simulations start from $\ket{N,0}$, with $z(0)=1$, zero number fluctuation, and zero coherence, and all Fermi--Hubbard simulations start from the N\'eel state.
The integration steps are $\delta t=0.003125$ for $N=255$ and $0.025$ for $N=31$ and the $2\times4$ lattice, and states are stored every $0.05$. Maxima are taken over this output grid. All errors vanish at $t=0$. For display, curves are shown only for $t\geq0.15$, and linear time axes retain the origin. The initial samples remain included in all calculations, and logarithmic panels display positive values with a floor of $10^{-16}$. No smoothing is applied, and the figure captions refer to these display conventions.
For $255$ bosons, the error panels show the centred running maximum of the absolute error over one time unit, which removes the fast oscillation of the error without hiding its peaks. Physical-time conversions follow App.~\ref{app:time_conversion}.

\subsection{Use of generative AI}
Generative AI tools assisted with programming, consistency checks, and language editing.
The authors designed the study, verified the implementation and numerical results, revised the manuscript, and take responsibility for its content.

\subsection{Acknowledgments}
T.O.M. thanks Tiantian Zhang for insightful discussions.

\bibliographystyle{apsrev4-2-italic}
\bibliography{references}

\appendix
\onecolumngrid

\section{Comparison methods and \pvqd benchmark}
\label{sec:integrators}

The conventional \varqrte baseline applies \rk directly to the parameters (\rktheta) in the fixed computational-basis representation.
At each stage it evaluates the unshifted driving terms $\mclvector^{(0)}$ and uses the regularized inverse $\dot\theta_{j}=g_{jj}V_{j}^{(0)}/(g_{jj}^{2}+\mu^{2})$ with $\mu=10^{-6}$.
This baseline neither changes chart nor projects the energy.
At step time $t_k$, \pvqd prepares the target $\ket{\tau_{k+1}}=U^{(2)}_{\delta t}\ket{\psi(\thetabf_k)}$ with a symmetric second-order product formula $U^{(2)}_{\delta t}$ and minimizes $\loss_{k+1}(\thetabf)=1-|\braket{\psi(\thetabf)|\tau_{k+1}}|^{2}$ over $\thetabf$, starting from $\thetabf_k$, to obtain $\thetabf_{k+1}$~\cite{Otten2019,Barison2021}.
We optimize this loss with \egtcg on the state sphere~\cite{FerreiraMartins2025}. A gate-angle \adam~\cite{Kingma2017} variant is compared only in Sec.~\ref{app:pvqd_targets}, where it did not converge within its tested epoch budget.
Direct second-order Trotter evolution applies $U^{(2)}_{\delta t}$ with the same term order.
All methods use the benchmark step and store the state every $0.05$ time units.
Section~\ref{app:pvqd_targets} gives the term order and the optimizer settings, and App.~\ref{app:ladder} gives the variants of the \rk sequence.

\subsection{The \pvqd benchmark}
\label{app:pvqd_targets}

This subsection specifies the optimizer settings and separates error in the short-time target from error in its variational projection.
At step time $t_k$, the product-formula target is

\begin{align}
    \ket{\tau_{k+1}^{(2)}}
    =U_{\delta t}^{(2)}\ket{\psi(\thetabf_k)},
    \qquad
    U_{\delta t}^{(2)}
    =\left[\prod_{r=1}^{R-1}e^{-i\delta t h_{r}P_{r}/2}\right]
     e^{-i\delta t h_{R}P_{R}}
     \left[\prod_{r=R-1}^{1}e^{-i\delta t h_{r}P_{r}/2}\right],
    \label{eq:app_pvqd_product_target}
\end{align}
where $H=h_{0}\identity+\sum_{r=1}^R h_{r}P_{r}$.

We omit the identity term, retain coefficients with magnitude above $10^{-12}$, and order the terms by decreasing $|h_{r}|$, breaking exact ties lexicographically by the Pauli string ($I<X<Y<Z$, most significant qubit first).
The loss of Sec.~\ref{sec:integrators} is evaluated with this target. To isolate the two errors, we repeat the run for 31 bosons with the diagnostic exact target

\begin{align}
    \ket{\tau_{k+1}^{\mathrm{ex}}}
    =\exp(-i\delta t H)\ket{\psi(\thetabf_k)},
    \label{eq:app_pvqd_exact_target}
\end{align}

evaluated classically.

\paragraph*{Optimizer settings.}

\egtcg performs at most 20 projection epochs on $\mathbb{S}^{2d-1}$ with a strong Wolfe line search ($c_{\rm W,1}=0.485$, $c_{\rm W,2}=0.999$), and all trial losses are counted. The \adam runs use at most 200 epochs with learning rate $10^{-2}$.
Both use a stopping tolerance of $10^{-12}$ on their native criteria, so \adam stops when the loss falls below it, and \egtcg when $[-\vecv^{\mathsf T}\vecu]^{2}/\norm{\vecu}<10^{-12}$, with $\vecv$ the negative Riemannian gradient of $\loss$ and $\vecu$ the conjugate direction, both real tangent vectors in $\mathbb{R}^{2d}$.
For $\loss>0$ and $\norm{\vecu}>0$, the line search starts from the geometric step $\eta=\arccos\!\left(\left[1+\left(\norm{\vecu}/(2\loss)\right)^{2}\right]^{-1/2}\right)\big/\norm{\vecu}$, where $\loss$ is the current projection loss and $\vecu$ the conjugate search direction, recomputed at every epoch. The first trial is $1.5\,\eta$, and later trials backtrack by factors of $0.5$ down to $10^{-6}$. If no trial satisfies both conditions, the last candidate is kept and counted as one epoch.
Both optimizers return their final iterate, and all benchmarks use the same settings.
\adam updates the gate angles of the circuit that loads the state, the binary hyperspherical circuit for the Bose--Hubbard register and the complex Hamming-weight circuit for the Fermi--Hubbard sectors, starting at every step from the angles that load the current state and with its moment estimates reset.
Because the hyperspherical angles depend affinely on these gate angles, $\thetabf=\thetabf_{0}+\mathsf L(\boldsymbol\gamma-\boldsymbol\gamma_{0})$ with a constant matrix $\mathsf L$, we evaluate the \adam gradient exactly as $\mathsf L^{\mathsf T}\nabla_{\thetabf}\loss$ through the analytical Jacobian of the state-preparation circuit rather than by differentiating the circuit.
We use our implementation of \egtcg, which reproduces that of Ref.~\cite{FerreiraMartins2025} to $5\times10^{-16}$.

\begin{figure}[!t]
    \centering
    \includegraphics[width=\textwidth]{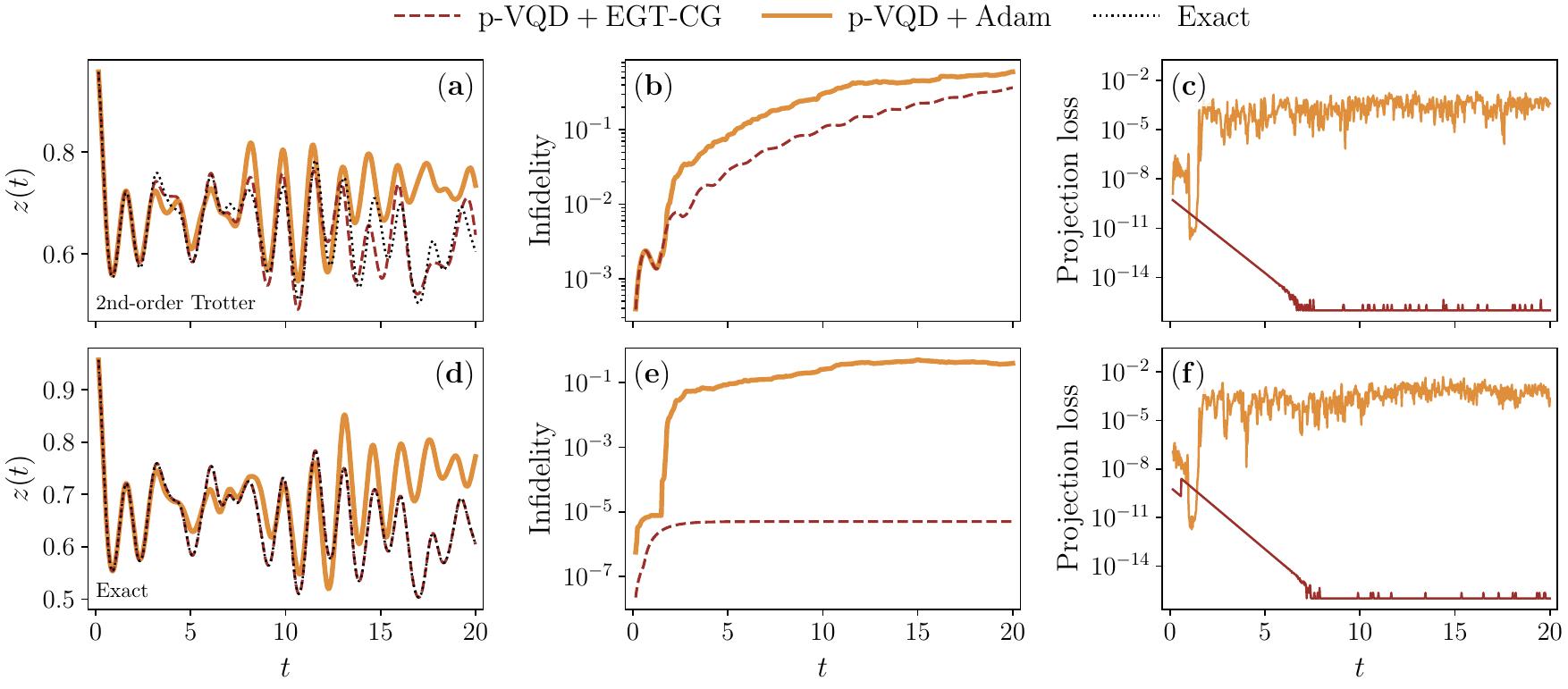}
    \caption{
    \textbf{Target versus projection error in \pvqd.}
    For $N=31$ bosons with $\delta t=0.025$, the upper row uses the second-order target, Eq.~\eqref{eq:app_pvqd_product_target}, and the lower row the exact target, Eq.~\eqref{eq:app_pvqd_exact_target}. Columns show the population imbalance, the infidelity to exact evolution, and the projection loss.
    With the second-order target \egtcg reaches a maximum projection loss of $6.7\times10^{-10}$ but an infidelity of $0.367$, whereas with the exact target its maximum infidelity is $5.0\times10^{-6}$. For a junction with $J/h=100$~Hz, $t=20$ corresponds to about $32$~ms.
Display conventions as in Sec.~\ref{sec:dynamics}.
    }
    \label{fig:app_pvqd_targets}
\end{figure}

\begin{figure}[!t]
    \centering
    \includegraphics[width=\textwidth]{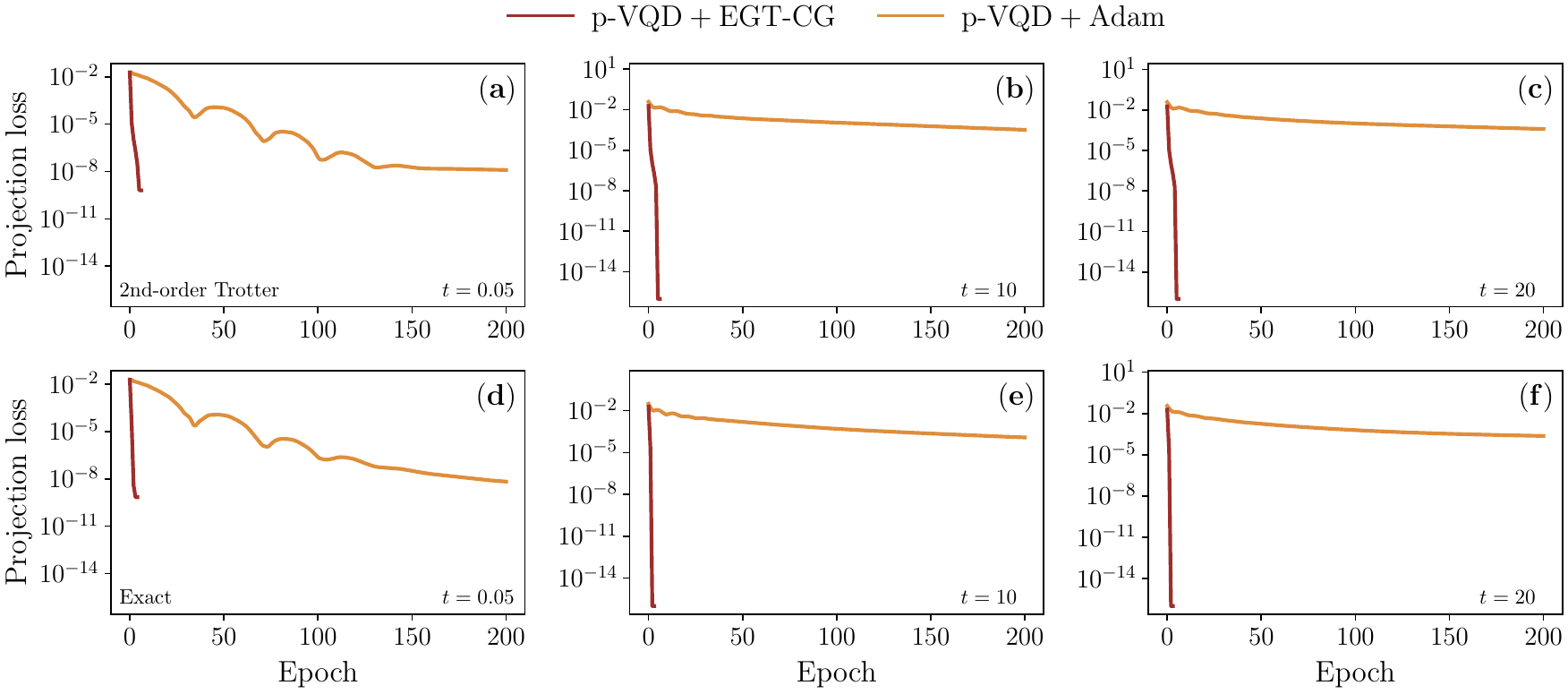}
    \caption{
    \textbf{Representative \pvqd optimization histories.}
    Projection loss at $t=0.05$, $10$, and $20$ for the second-order target (upper row) and the exact target (lower row).
    With the second-order target, \egtcg stops after six epochs at every step, whereas \adam exhausts its 200 epochs.
    }
    \label{fig:app_pvqd_histories}
\end{figure}

With the second-order target, \egtcg reaches a maximum projection loss of $6.7\times10^{-10}$ with 33 times fewer epochs and 3.0 times fewer loss evaluations than \adam (Table~\ref{tab:pvqd_optimizer_counts}).
It meets its stopping criterion after six epochs at every step, and its trajectory follows direct Trotter evolution, as expected when the target dominates the error.
\adam, in contrast, exhausts its 200-epoch budget at every step and leaves projection losses of up to $2.2\times10^{-3}$, so that its maximum infidelity, $0.60$, exceeds that of its target.
This non-convergence refers to the tested budget of 200 epochs at learning rate $10^{-2}$, with moments reset at every step. It is not a general ranking of the two optimizers, which also work in different parameter spaces with different stopping criteria.
A small projection loss measures agreement with the target rather than with exact evolution: with the exact target the maximum infidelity of \egtcg falls to $5.0\times10^{-6}$, whereas \adam, with projection losses of up to $5.0\times10^{-3}$, still reaches $0.50$ (Figs.~\ref{fig:app_pvqd_targets} and~\ref{fig:app_pvqd_histories}).

\input{tables/pvqd_optimizer_counts.tex}

\section{Observed half-fidelity times and conversion to physical time}
\label{app:time_conversion}

All simulations use dimensionless Hamiltonians $H_{\rm num}$ and dimensionless times $t$, and no plotted axis is in seconds.
Assigning an energy unit $\varepsilon$, so that $H_{\rm phys}=\varepsilon H_{\rm num}$, gives
\begin{equation}
 t_{\rm phys}=\frac{\hbar\,t}{\varepsilon}.
 \label{eq:time_conversion}
\end{equation}
In all benchmarks the hopping is set to one, $J_{\rm num}=t_{\rm h,num}=1$, so that $\varepsilon$ is the physical hopping energy.
For the Bose--Hubbard model this gives $t_{\rm phys}=\hbar t/J_{\rm phys}=t/(2\pi\nu_{B})$ with $\nu_{B}=J_{\rm phys}/h$, and for the Fermi--Hubbard model $t_{\rm phys}=\hbar t/t_{\rm h,phys}=t/(2\pi\nu_{F})$ with $\nu_{F}=t_{\rm h,phys}/h$.
This generic conversion is the primary statement.
The dimensionless models fix only the ratios $U/J$ and $U/t_{\rm h}$, so the simulations do not determine a unique time in seconds without an external calibration.
Here $J$ is the single-particle hopping amplitude, $-J(\ophat{a}{L}^{\dagger}\ophat{a}{R}+{\rm h.c.})=-2JJ_x$, not the coefficient of $J_x$.
A frequency $\nu=J/h$ should not be confused with an angular frequency $J/\hbar$, for which the same number in s$^{-1}$ gives a time unit $2\pi$ times longer, nor with the Rabi angular frequency $2J/\hbar$.

For scale only, we quote seconds for one common illustrative reference, $\nu_{\rm ref}=\nu_{B}=\nu_{F}=100$~Hz, for both systems, so that one time unit is $1/(200\pi)$~s $=1.59$~ms.
With this reference the interaction is $U/h=(5/N)\times100$~Hz $=500/N$~Hz for the bosons, that is $16.1$~Hz for $N=31$ and $1.96$~Hz for $N=255$, and $U/h=400$~Hz for the fermions.
The reference is a convention and not a calibration of either model to a specific experiment.
Other choices are equally possible, and all converted values scale as $100~{\rm Hz}/\nu$.
The converted times are neither measured lifetimes nor hardware coherence requirements nor simulation run times.
With this reference the computed windows of the figures correspond to $0.239$~s ($N=255$, $t=150$), $15.9$~ms, $31.8$~ms, and $0.477$~s ($N=31$, $t=10$, $20$, and $300$), and $79.6$~ms ($2\times4$ lattice, $t=50$).

Table~\ref{tab:half_life} lists the observed half-fidelity times, Eq.~\eqref{eq:half_life}, of all methods, with the same time step for every method of a benchmark, and their conversion with this reference.
\varqrte+\rkx is an internal ablation, \eprk without the energy projection, and not a competing method.

\input{tables/half_life.tex}

\section{Benchmark Hamiltonians, supports, and symmetries}
\label{app:hamiltonians}

\paragraph*{Two-mode Bose--Hubbard model.}

The bosonic Josephson junction is described by the Hamiltonian of Eq.~\eqref{eq:bose_hubbard}~\cite{Raghavan1999,Links2006,Buonsante2012}, where $\hat a_{\mu}^{\dagger}$ creates a boson in mode $\mu\in\{L,R\}$, $\hat n_{\mu}=\hat{a}_{\mu}^{\dagger}\hat{a}_{\mu}$, $J$ is the single-particle hopping amplitude, so that the hopping term equals $-2JJ_x$ with $J_x$ defined below, $U$ the on-site interaction, and $\Delta$ the bias.

For $\Delta=0$ and $J>0$, $\Lambda=UN/(2J)$ labels the interaction strength.
In the mean-field description of Ref.~\cite{Raghavan1999}, with imbalance $z$ and relative phase $\phi$, the energy per particle in units of $J$ is $\Lambda z^{2}/2-\sqrt{1-z^{2}}\cos\phi$. For $z(0)=1$ this energy is $\Lambda/2$, independent of the undefined phase, whereas every state with $z=0$ has energy at most $1$. The imbalance can therefore not reach zero when $\Lambda>2$, the mean-field self-trapping condition for this initial state. For finite $N$ the quantum dynamics has no sharp threshold, and $\Lambda=2.5$ lies in the self-trapped regime.

We use two parameter sets, both with $\Delta=0$, $J=1$, $\Lambda=2.5$, and the initial state $\ket{N,0}$: $N=31$ ($U=5/31$) and $N=255$ ($U=5/255$).
\emph{Support.} $H$ conserves the total number $N=\ophat{n}{L}+\ophat{n}{R}$, so evolution from an $N$-boson state stays in the $N+1$ states $\ket{m,N-m}$.
The compact binary map sends $\ket{m,N-m}$ to the bit string of $m$ on $n=\lceil\log_{2}(N+1)\rceil$ qubits~\cite{Arseniev2024}.
For $N=31$ and $N=255$ the sector has dimension $2^{n}$ with $n=5$ and $8$, so the state-preparation circuit covers the full register, $d=2^{n}$.
In this basis $H_{mm}=U[m(m-1)+(N-m)(N-m-1)]/2+\Delta(m-N/2)$ and $H_{m+1,m}=-J\sqrt{(m+1)(N-m)}$.
\emph{Symmetries.} $H$ is real in this basis.
For $\Delta=0$ it also commutes with the exchange of the two wells, $m\mapsto N-m$.
The initial state $\ket{N,0}$ is not invariant under this exchange, so the dynamics uses both parity sectors, and we do not reduce the sector further.
For $N=31$ the qubit Hamiltonian contains $58$ non-identity Pauli strings (coefficient threshold $10^{-12}$) in 24 qubit-wise-commuting groups, and for $N=255$ it contains $604$ in $192$ groups. The spectral widths are $W=75.3$ ($N=31$) and $624$ ($N=255$).
We monitor $z(t)=2\braket{J_z}/N$, $\Var_{\psi(t)}(\hat z)=4\Var(J_z)/N^{2}$, and $C(t)=2\braket{J_x}/N$, with $(J_z)_{mm}=m-N/2$ and $(J_x)_{m+1,m}=\sqrt{(m+1)(N-m)}/2$.
The change from delocalized to self-trapped dynamics concerns evolution from a localized state~\cite{Milburn1997,Links2006} and is distinct from an equilibrium ground-state transition.

\paragraph*{Fermi--Hubbard model on the $2\times4$ lattice.}
For $t\geq0$ the Hamiltonian is $H\equiv H_{\rm f}$ of Eq.~\eqref{eq:fh_hamiltonian}, with $t_{\rm h}=1$ and $U=4$, on the open $2\times4$ rectangular lattice of the main text: two legs of four sites joined by four rungs, $L=8$ sites, and 10 nearest-neighbor bonds (6 along the legs and 4 rungs), with open boundaries in both directions.
The initial state is the N\'eel state, and the sudden hopping quench, with its pre-quench Hamiltonian, is defined in Sec.~\ref{sec:hubbard}.
All Fermi--Hubbard methods use the same lattice, boundary conditions, initial state, and Hamiltonian.
The $2L=16$ spin-orbital modes are ordered with the spin-up block first and sites along a snake path, and mode $m$ is qubit $m$ under the Jordan--Wigner transformation~\cite{JordanWigner1928}.
\emph{Support.} $H$ conserves the particle numbers $N_\uparrow$ and $N_\downarrow$ separately.
The eight fermions fill the lattice at half filling. The state-preparation circuit covers the sector of fixed total number $N=8$, the $d=\binom{16}{8}=12870$ basis states of Hamming weight $8$, a subspace of the $2^{16}$-dimensional register on which a Hamming-weight state-preparation circuit is fully expressive.
The N\'eel state, with up spins on the even and down spins on the odd sublattice, has $N_\uparrow=N_\downarrow=4$, so the dynamics stays in the smaller dynamically invariant fixed-$(N_\uparrow,N_\downarrow)=(4,4)$ sector of dimension $\binom{8}{4}^{2}=4900$, which the prepared sector contains but the circuit does not single out.
\emph{Symmetries.} $H$ also has $SU(2)$ spin symmetry and lattice reflection symmetries, and at half filling particle--hole symmetry, none of which we use.
The spectral width in the represented sector is $W=26.0$.
The N\'eel state has zero energy, so $\tau_{\energy}=10^{-6}$.
The observables are the staggered magnetization $m_{s}=L^{-1}\sum_i(-1)^i\braket{n_{i\uparrow}-n_{i\downarrow}}$, where $(-1)^i$ along the snake path equals the lattice parity of row plus column, the double occupancy $D=L^{-1}\sum_i\braket{n_{i\uparrow}n_{i\downarrow}}$, and the nearest-neighbor spin correlation $C_{\rm nn}$, the bond average of $\braket{S^{z}_{i}S^{z}_{j}}$. The charge imbalance $L^{-1}\sum_i(-1)^i\braket{n_{i\uparrow}+n_{i\downarrow}}$ stays zero for this initial state.

\paragraph*{Fermi--Hubbard chart atlas.}

The binary atlas does not preserve the particle number.
We use the identity and eight fixed frames $U_c=G_bZG_a$.
Here $G_a$ and $G_b$ are random networks of $2L$ layers of number-conserving Givens rotations with random occupation phases, and $Z=\exp(i\sum_{i<j}\phi_{ij}n_in_{j})$ is a diagonal two-body phase with random $\phi_{ij}$ (seed 2026).
Givens rotations with one-body phases alone map every Slater determinant, including the initial basis state, to another Slater determinant, so the frames would form a restricted family. The two-body phase removes this restriction.
Every frame acts classically on the prepared amplitudes.

\paragraph*{Fermi--Hubbard baselines and measurements.}

Second-order Trotter evolution uses number-conserving factors.
All diagonal terms form one factor, and the $XX$ and $YY$ words of each hopping bond and spin form one Givens rotation, ordered by decreasing coefficient magnitude as for the Bose--Hubbard model.
\pvqd uses this product formula as its target, with the optimizer settings of App.~\ref{app:pvqd_targets}. \egtcg acts on the state sphere and \adam on the $3d-2$ gate angles of the complex Hamming-weight state-preparation circuit that loads the sector.
For finite shots, the Hamiltonian is measured in number-conserving groups: one diagonal group in the occupation basis, and hopping groups of bilinears $\hat c^{\dagger}_p\hat c_q+{\rm h.c.}$ on disjoint mode pairs, formed by greedy matching.
Each bilinear is diagonalized by the fermionic Givens rotation $G_{pq}(\pi/4)$, which preserves the particle number, so the outcomes are sector basis states.
This gives 4 groups for the $2\times4$ lattice, for the unrotated Hamiltonian. A direct Pauli decomposition of a rotated Hamiltonian $H_c$ may require more groups and was not studied. The route used for the estimator-level counts appends the circuit of $U_c$ and measures the bare $H$ in its four groups (Sec.~\ref{sec:charts}), and its frame, routing, and native-gate cost was not benchmarked.

Table~\ref{tab:hubbard_cost} compares the number of quantities to be estimated per estimate of \mclvector for the $2\times4$ lattice, $3d-1$ state energies for our estimator, each measured in the listed number of groups, against $M(M+1)/2$ metric entries plus $M$ vector entries for a dense metric. The ratio counts expectation values before they are resolved into measurement settings.
The last column gives the CNOT count of a complex Hamming-weight state-preparation circuit for the sector, compiled with the \texttt{Qibo} transpiler, which prepares the same family of states with $3d-2$ angles. Its CNOT depth is $2.33\times10^{6}$. The $M=2d-1$ state coordinates enter the equations of motion, whereas $3d-2$ counts the gate angles of this loading circuit.

\input{tables/hubbard_cost.tex}

\section{Finite-shot comparisons and controls}
\label{app:finite_shots}

This appendix collects three sampled studies with distinct designs, all for $N=31$ bosons with $\delta t=0.025$. The paired comparison of \eprk and \rkx uses ten seed pairs to $t=300$ with pointwise 95\% seed-bootstrap intervals (Sec.~\ref{app:shot_projection_ablation}). The EP-only budget sweep uses 20 replicas to $t=10$ with 16th--84th percentile bands (Sec.~\ref{app:shot_scaling}). The metric-only control uses ten seeds to $t=20$ with 16th--84th percentile bands (Sec.~\ref{sec:metric_control}). The last subsection gives stability bounds for vector and metric errors.

\subsection{Energy correction under sampling}
\label{app:shot_projection_ablation}
\paragraph*{Design.}
For the comparison of Sec.~\ref{sec:finite_shots_main}, \varqrte+\eprk and \varqrte+\rkx were run for the $N=31$ junction ($J=1$, $\Lambda=2.5$, initial state $\ket{N,0}$, $\delta t=0.025$, outputs every $0.05$, analytical metric) at $S=10^{4}$, $10^{5}$, and $10^{6}$ shots per qubit-wise-commuting group, with ten seeds per budget and the same seeds in both arms, giving 60 trajectories to $t=300$ (12000 steps each).
For each budget and arm, seeds $r=0,\ldots,4$ were run to $t=150$, extended to $t=200$, and then to $t=300$, and seeds $r=5,\ldots,9$ were run to $t=200$ and then extended to $t=300$, all with the same protocol. Every extension restarted from the saved state, without resetting the random streams or the sampled reference energy, and the continued states were checked to equal the saved ones. Each seed contributes one trajectory per budget and arm.
All 60 trajectories are finite and normalized, and the arm without correction makes no correction calls.
The ideal-expectation references were recomputed to $t=300$ with the same settings and agree bitwise with the references computed to $t=200$.

\paragraph*{Quantities.}
For each trajectory we compute the time-averaged infidelity $\bar I=T^{-1}\int_{0}^{T}I(t)\,{\rm d}t$ with $T=300$ (trapezoidal rule over $0\leq t\leq300$, divided by $300$), the final infidelity, the maximum over $t\leq300$ of the relative energy error $|\energy_{\psi}(t)-\energy_{0}|/\energy_{0}$ against the exact $\energy_{0}=75$ (the sampled target of the correction is not used), and the root-mean-square errors of $z$, $C$, and $\Var_{\psi(t)}(\hat z)$ against exact evolution on the output grid.
Tables and figures report means of these per-run values over the ten seeds, and the observable figure shows the mean of the per-run absolute errors, not the absolute error of the mean.
Intervals are 95\% bootstrap intervals of the mean from 10000 resamplings of the seed index (seed 2026), with one index matrix shared by both arms, all budgets, all quantities, and all times. Paired differences $D=\bar I_{\rkx}-\bar I_{\eprk}$ use the same resamplings.
They are pointwise, not adjusted for the three budgets or the several quantities, and the analysis is exploratory. With ten seed pairs, percentile bootstrap intervals are empirical and do not guarantee nominal coverage.

\begin{figure*}[!t]
\centering
\includegraphics[width=\textwidth]{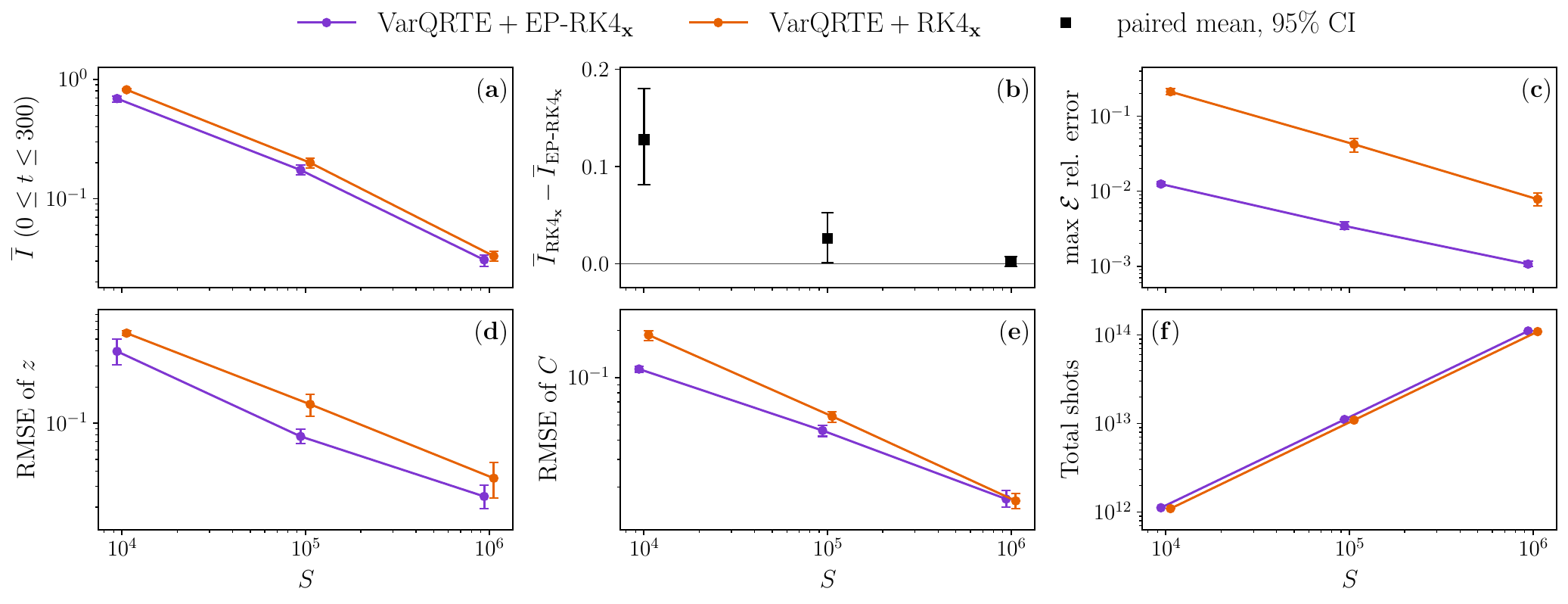}
\caption{\textbf{Energy correction under sampling: summary} ($N=31$, $t\leq300$). \textbf{(a)} Time-averaged infidelity against the shots $S$ per group. \textbf{(b)} Paired difference $\bar I_{\rkx}-\bar I_{\eprk}$. \textbf{(c)} Mean of the per-run maximum relative energy error against $\energy_{0}=75$. \textbf{(d, e)} Root-mean-square errors of $z$ and $C$. \textbf{(f)} Total shots per trajectory, as recorded. Points are means over ten seeds, and error bars are 95\% bootstrap intervals of the mean.}
\label{fig:shot_projection_summary}
\end{figure*}

\begin{figure*}[!t]
    \centering
    \includegraphics[width=\textwidth]{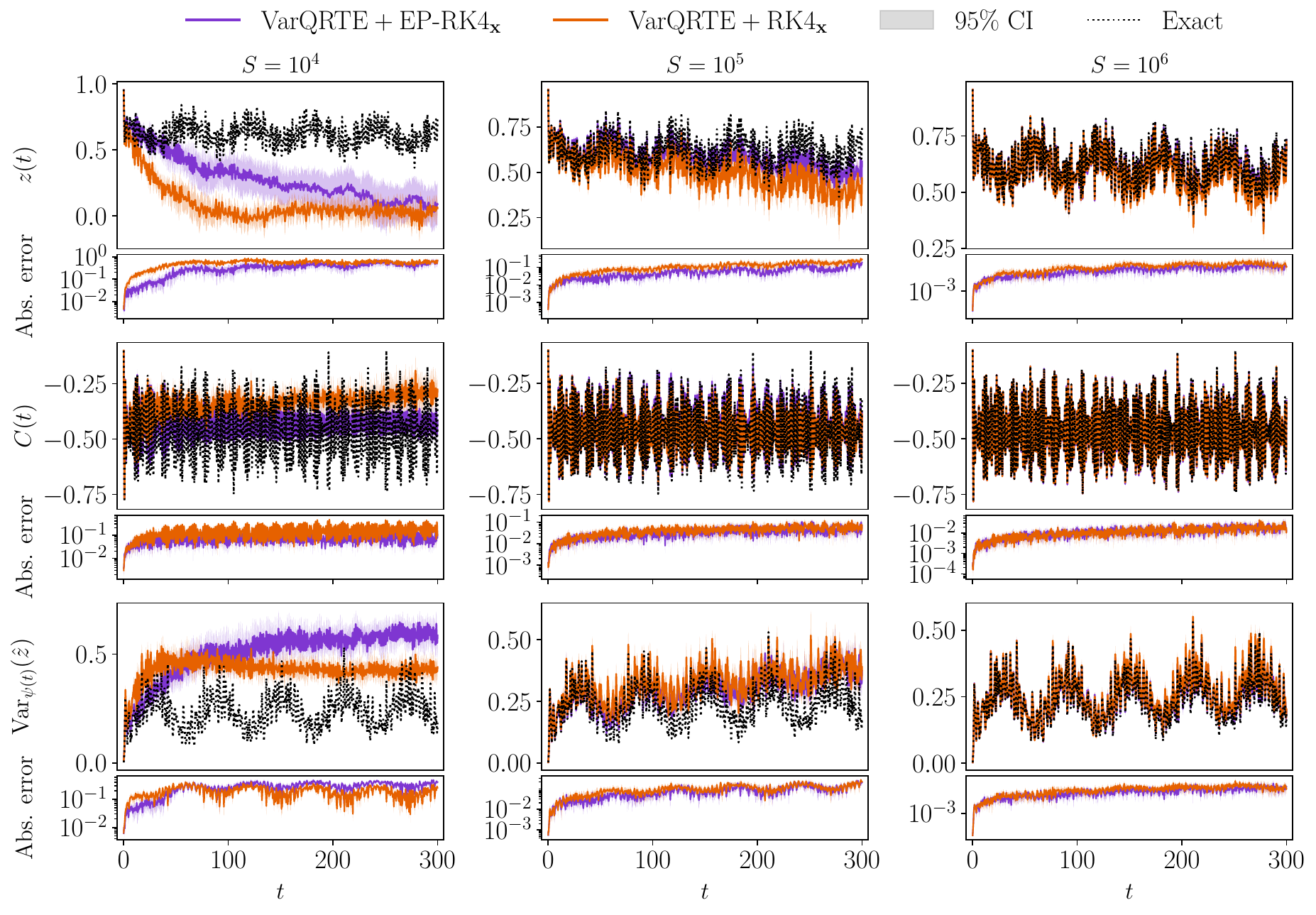}
    \caption{
        \textbf{Energy correction under sampling: observables.} Population imbalance $z(t)$, coherence $C(t)$, and number fluctuation $\Var_{\psi(t)}(\hat z)$ for $0\leq t\leq300$ at $S=10^{4}$, $10^{5}$, and $10^{6}$, each with the mean of the per-run absolute errors below.
        Lines are means over ten seeds, shades are point-wise $95\%$ bootstrap intervals of the mean, and exact evolution is black dotted.
        Display conventions as in Sec.~\ref{sec:dynamics}.
    }
    \label{fig:shot_projection_observables}
\end{figure*}

\paragraph*{Results.}
Table~\ref{tab:shot_projection_ablation} and Fig.~\ref{fig:shot_projection_summary} summarize the comparison.
The paired difference in $\bar I$ is positive for all ten seeds at $10^{4}$ and its interval excludes zero at $10^{4}$ and $10^{5}$, while at $10^{6}$ the interval includes zero.
The mean maximum relative energy error is smaller with the correction at every budget.
Same-state reuse of scalar energies would lower the extra cost of the correction to $1.99\%$, $1.25\%$, and $1.22\%$ (Table~\ref{tab:shot_projection_ablation}). This is an accounting estimate. It does not change the recorded trajectories, and a run with reuse could differ, because a reused estimate is selected by the acceptance test.
At $10^{4}$ the observables of both arms deviate visibly from exact evolution, and less so with the correction (Fig.~\ref{fig:shot_projection_observables}). At $10^{6}$ both follow it closely.
The comparison does not establish an advantage at equal total cost, nor beyond the tested budgets.

\input{tables/shot_projection_ablation.tex}

\subsection{Closed-loop finite-shot evolution}
\label{app:shot_scaling}

A study with the energy-corrected integrator only characterizes how the sampling error scales with the budget for the same $N=31$ junction up to $t=10$.
For each of six budgets, $S=10^{4},\ldots,10^9$ shots per measurement group, we evolve 20 independent trajectories (replicas) to $t=10$ with sampled measurement outcomes instead of ideal expectation values, where a measurement group is one of the 24 qubit-wise-commuting groups of the 58 Pauli terms of $H$~\cite{Verteletskyi2020}.
The metric stays analytical, while the vector, the energy checks and projections, the reference energy $\energy_{0}$, and the observable readout are sampled, and because sampling errors feed back into later states, each replica follows its own trajectory.
We include sampling noise only, without gate or readout errors.
Since \eprk is a fixed-step method, every budget runs an identical algorithm with $\delta t=0.025$, and the projection uses a statistical acceptance rule (Sec.~\ref{sec:shots_methods}).
We denote by $\psi_{\rm ref}$ the ideal-expectation \eprk trajectory, whose infidelity at $t=10$ is $1.94\times10^{-4}$.

\begin{figure}[!t]
\centering
\includegraphics[width=3.4in]{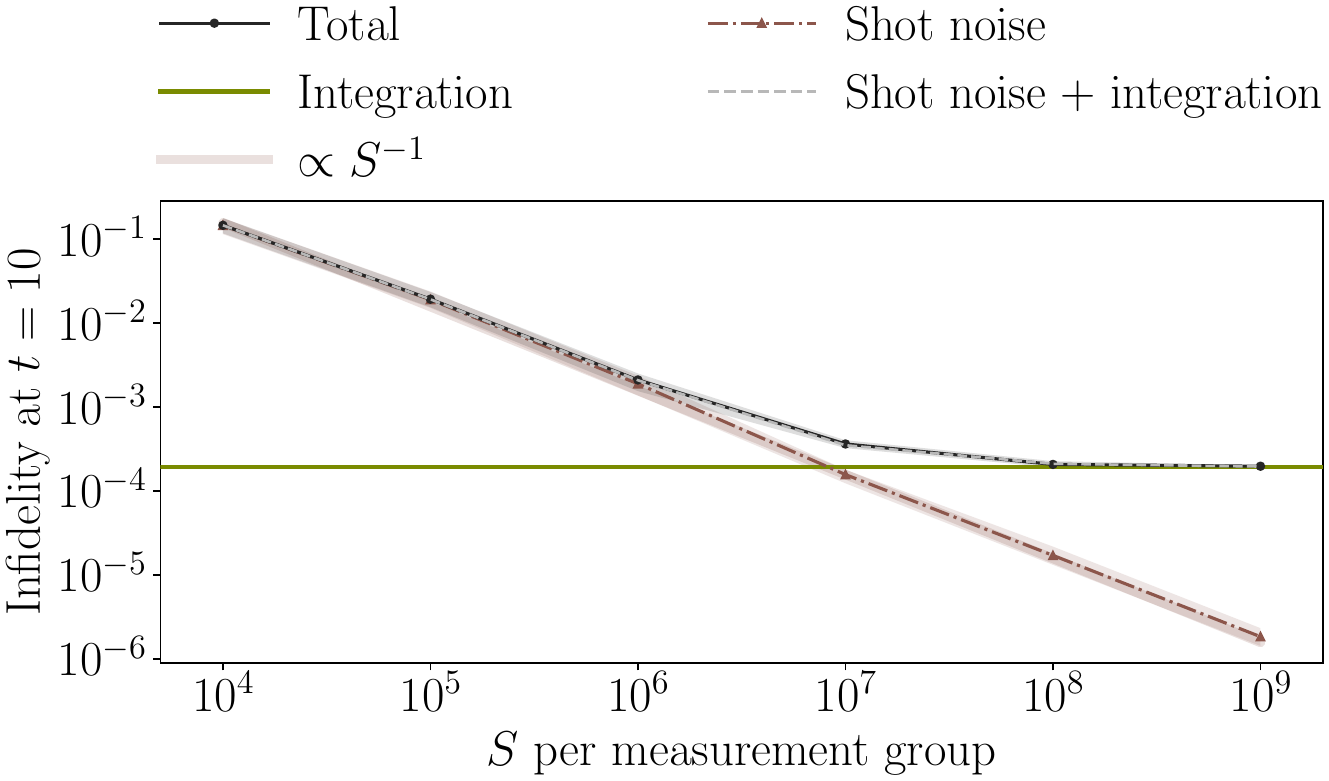}
\caption{
\textbf{Sampling and integration errors at $t=10$.}
For $N=31$ bosons, three trajectories are compared, exact evolution $\psi_{\rm ex}$, the ideal-expectation \eprk trajectory $\psi_{\rm ref}$, and sampled replicas $\psi_{r}$.
The total error is the mean infidelity $I(\psi_{r},\psi_{\rm ex})$ over 20 replicas, the shot noise is the mean $I(\psi_{r},\psi_{\rm ref})$, and the integration error $I(\psi_{\rm ref},\psi_{\rm ex})$ does not depend on the budget.
The dashed curve is the sum of the latter two.
The horizontal axis counts shots per measurement group, and the stripe guides an $S^{-1}$ dependence.
For a junction with $J/h=100$~Hz, $t=10$ corresponds to about $16$~ms.}
\label{fig:shot_error_vs_shots}
\end{figure}

Fig.~\ref{fig:shot_error_vs_shots} separates sampling from integration error.
The infidelity between a replica and $\psi_{\rm ref}$ measures the accumulated effect of the sampled protocol, including its influence on numerical decisions such as the projection test.
Once the metric is analytical, the sampled auxiliary-state energies (Eq.~\eqref{eq:gradient_hardware}) are the main source of sampling error.
The replica mean of this shot-noise infidelity falls from $0.146$ at $10^{4}$ shots per group to $1.84\times10^{-6}$ at $10^9$, and a power-law fit gives an exponent of $-0.992\pm0.005$, consistent with inverse-shot scaling over the tested budgets.
The total error approaches the integration error of $\psi_{\rm ref}$, the two contributions being equal near $10^7$ shots per group, and beyond this crossover, further shots give diminishing reductions in the total error unless the integration error is also reduced.
At $10^7$ shots per group, a trajectory to $t=10$ costs $3.7\times10^{13}$ shots in total, including gradients, energy checks, and readout.

\begin{figure*}[!t]
\centering
\includegraphics[width=\textwidth]{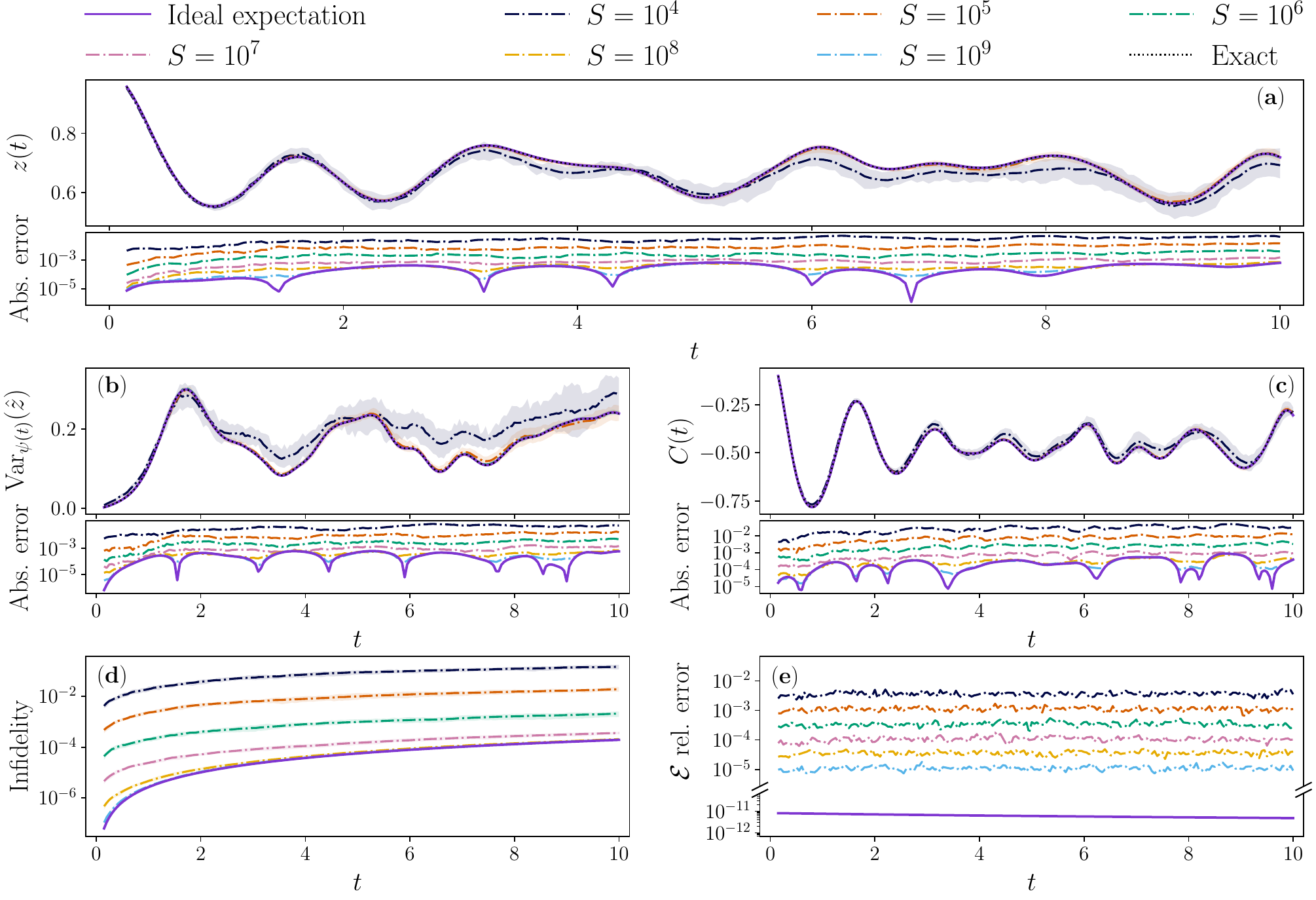}
\caption{
\textbf{Finite-shot self-trapping dynamics.}
$N=31$ bosons for $0\leq t\leq10$, with the layout of Fig.~\ref{fig:n255}: exact curves (black dotted), the ideal-expectation \eprk trajectory $\psi_{\rm ref}$ (solid purple), and replica means at $10^{4}$--$10^9$ shots per measurement group (colored, dash-dotted), with bands spanning the 16th to 84th percentiles of 20 replicas.
Observable values include sampled readout, whereas the infidelity is evaluated offline.
Error curves average the absolute errors of individual replicas, so fluctuations of opposite sign do not cancel in them.
For a junction with $J/h=100$~Hz, $t=10$ corresponds to about $16$~ms.
Display conventions as in Sec.~\ref{sec:dynamics}.
}
\label{fig:finite_shot_mosaic}
\end{figure*}

The observables of the sampled trajectories stay close to the exact curves even at $10^{4}$ shots per group (Fig.~\ref{fig:finite_shot_mosaic}), and we explain below why this agreement does not certify the state.

\input{tables/shot_budget_resources.tex}

Table~\ref{tab:shot_budget_resources} summarizes the sweep.

Each replica makes 400 steps with 1600 {evaluations of \mclvector}, and the median total number of shots grows in proportion to the budget, from $3.72\times10^{10}$ to $3.72\times10^{15}$ per trajectory.
None of the 120 trajectories had a failed projection, and the mean number of projected steps per replica lies between 17 and 24 of 400.
The fitted exponent of the shot-noise contribution is $-0.992\pm0.005$ over all budgets (95\% interval $[-1.001,-0.982]$) and $-1.007\pm0.006$ when the budget of $10^{4}$ shots per group is excluded.

\paragraph*{Why the observables look accurate.}

Increasing the budget reduces the infidelity much more visibly than the errors of energy and observables, and the observable curves stay close to the exact ones even at $10^{4}$ shots per group, where the mean final infidelity is $0.146$.
Three effects contribute to this.
The plotted lines are means over 20 replicas, so fluctuations of opposite sign partly cancel, and the fluctuating part of a mean is about $\sqrt{20}\approx4.5$ times smaller than that of a single trajectory. The error panels avoid this cancellation, and the bands show the spread of individual trajectories.
In addition, an observable probes only one direction of the state error.
To first order $\delta\braket{O}=2\Re\bra{\delta\psi}(O-\braket{O})\ket{\psi}$, so an error orthogonal to $(O-\braket{O})\ket{\psi}$ changes the fidelity but not $\braket{O}$. Second-order terms, of order $I$, are not negligible at the largest infidelities, so this argument is qualitative.

For $z$ at $S=10^{4}$, the measured per-replica root-mean-square error is $3.8\times10^{-2}$, about half the $0.076$ temporal standard deviation of $z(t)$ along the trajectory, so a single observable can stay close to its exact value while the fidelity is substantially reduced.
Finally, a unit of time contains 160 {evaluations of \mclvector}, and fresh measurement noise can partly average across many evaluations, although the closed-loop state errors are correlated in time.
Agreement of a few observables therefore does not certify the state, for which the infidelity is the stringent diagnostic.

\paragraph*{How the two errors combine.}

In a small-error description, let $\boldsymbol\delta_{0}$ be the displacement of $\psi_{\rm ref}$ from exact evolution and $\boldsymbol\delta_{r}$ the additional displacement of replica $r$, so that $I(\psi_{r},\psi_{\rm ex})\simeq\|\boldsymbol\delta_{0}+\boldsymbol\delta_{r}\|^{2}=\|\boldsymbol\delta_{0}\|^{2}+\|\boldsymbol\delta_{r}\|^{2}+2\Re\langle\boldsymbol\delta_{0},\boldsymbol\delta_{r}\rangle$.
The cross term can be negative for a given replica, and a sampled trajectory can then be closer to exact evolution than $\psi_{\rm ref}$ by chance.
Since $\sqrt I$ is the trace distance between pure states, $\sqrt{I(\psi_{r},\psi_{\rm ex})}\geq|\sqrt{I(\psi_{\rm ref},\psi_{\rm ex})}-\sqrt{I(\psi_{r},\psi_{\rm ref})}|$, so a substantial cancellation requires state-error amplitudes of comparable size.
When the cross term averages to zero, the mean total infidelity is close to the sum of the two contributions, and in Table~\ref{tab:shot_budget_resources} this sum matches the measured total within 4\% at every budget.
The lines and bands include noise propagated through later states and numerical decisions, so they are neither standard errors of a single measurement nor confidence intervals on the mean.

\subsection{Metric-only control with a sampled Fubini--Study metric}
\label{sec:metric_control}

To quantify what the analytical metric saves, we repeat the ideal-expectation \eprk run for $N=31$ bosons ($J=1$, $\Lambda=2.5$, $\delta t=0.025$, $0\leq t\leq20$) with the metric replaced by a sampled estimate and nothing else changed.
The vector, all energies, the chart choice, and the observable readout are computed exactly, in deterministic floating point, so the metric is the only noisy input.
We estimate the full Fubini--Study metric, all $2016$ independent entries of the $63\times63$ matrix including its diagonal, at every \rk stage from fresh samples, in $2268$ blocks of $S$ shots per stage, or $7.26\times10^{6}\,S$ shots per trajectory.
Because the two factors of the connection term come from independent samples, the raw estimate is unbiased entrywise.
Every budget uses the same bounded energy correction toward the initial energy $\energy_{0}=75$: a correction that cannot reach $\energy_{0}$ within its displacement cap keeps the normalized unprojected state, and the next step aims at the same $\energy_{0}$ (App.~\ref{app:metric_control}).

\begin{figure}[!t]
\centering
\includegraphics[width=.9\textwidth]{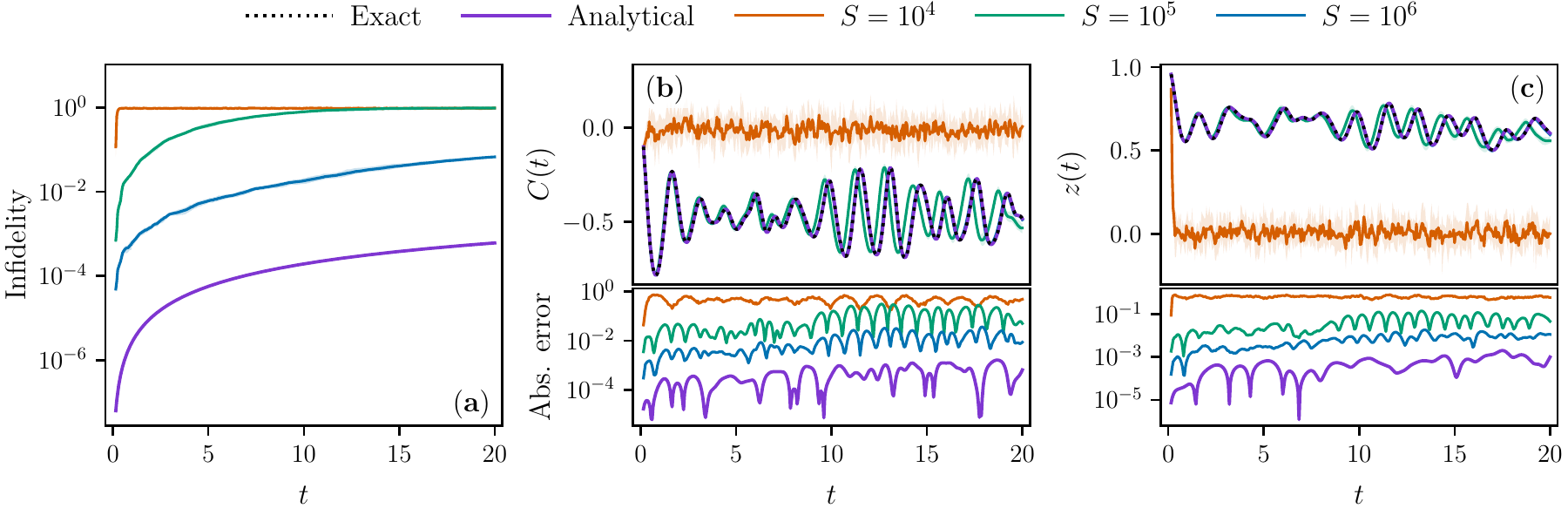}
\caption{
\textbf{Metric-only control with a sampled Fubini--Study metric.}
For $N=31$ bosons, \eprk ($\delta t=0.025$) uses either the analytical metric (purple) or a full Fubini--Study metric sampled with $S=10^{4}$ (orange), $10^{5}$ (green), or $10^{6}$ (blue) shots per block at every \rk stage, while the vector and all energies are exact. Exact evolution is black dotted.
\textbf{(a)} Infidelity, \textbf{(b)} coherence $C(t)$, and \textbf{(c)} population imbalance $z(t)$, each of (b) and (c) with its absolute error below.
Lines are means over 10 seeds, error curves average the absolute errors of the individual seeds, and shades span the 16th to 84th percentiles. Both are descriptive, not confidence intervals.
The exact-metric control with the same spectral floor coincides with the analytical curve and is drawn once.
At $S=10^{4}$, most energy corrections fail (Sec.~\ref{sec:metric_control}).
Display conventions as in Sec.~\ref{sec:dynamics}.
}
\label{fig:metric_ablation}
\end{figure}

All $30$ sampled trajectories, ten seeds per budget, reach $t=20$ (Fig.~\ref{fig:metric_ablation}).
With $S=10^{5}$ and $10^{6}$ shots per block, every energy correction succeeds and the energy stays within $7.5\times10^{-5}$ of $\energy_{0}$, yet the time-averaged infidelity is $0.66\pm0.01$ and $0.024\pm0.003$ (mean and sample standard deviation over seeds), whereas the analytical metric keeps the infidelity below $6.1\times10^{-4}$.
At $S=10^{4}$, 7948 of the 8000 energy corrections fail to reach $\energy_{0}$ within the cap, the energy drifts by up to $37.3$, and the time-averaged infidelity is $0.959\pm0.003$.
These trajectories are complete but neither accurate nor energy-conserving.
In this control, the sampled metric is followed by a quotient spectral floor, inversion, and an analytical horizontal lift, and the observed degradation concerns this combined procedure. It does not isolate the effect of metric noise from that of the stabilization. Beyond its measurement cost, this procedure produced larger trajectory errors and, at $S=10^{4}$, defeated the energy correction.
It tests one generic estimator of a metric that is known analytically for this state-preparation circuit, with an exact vector.
It does not characterize all metric estimators or all \varqrte schemes, nor the combined effect of noisy vectors and metrics.

\subsection{Metric-only control: estimator and settings}
\label{app:metric_control}

This subsection specifies the control of Sec.~\ref{sec:metric_control}.

\emph{Estimator.} With $D_{j}=\partial_{j}\boldsymbol\psi$, the Gram entries $G_{j\ell}=\Re\braket{D_j|D_\ell}$ are estimated from flagged derivative states and an interference ancilla: $63$ Bernoulli blocks for the diagonal and $1953$ three-outcome blocks for the off-diagonal entries. The connection $\zeta_{j}=\braket{D_{j}|\psi}$ is estimated, real and imaginary parts separately, in two independent replicas A and B ($252$ blocks), and
\begin{equation}
\widehat{\metric}^{\textrm{FS}}=\widehat{G}-\tfrac12\Re\!\left(\boldsymbol\zeta_{A}\boldsymbol\zeta_{B}^{\dagger}+\boldsymbol\zeta_{B}\boldsymbol\zeta_{A}^{\dagger}\right).
\label{eq:fs_estimator}
\end{equation}
Each entry of this raw estimate is unbiased because the replicas are independent. The spectral floor and the inversion below are nonlinear, so $\dot\thetabf$ is not unbiased.
A stage uses $63+1953+252=2268$ blocks of $S$ shots, drawn fresh at each of the $3200$ stages, which gives $7{,}257{,}600\,S$ shots per trajectory: $7.26\times10^{10}$, $7.26\times10^{11}$, and $7.26\times10^{12}$ for $S=10^{4}$, $10^{5}$, and $10^{6}$.
Counts are drawn from the exact outcome distribution of each block, which is equivalent in law to $S$ ideal shots, and gate and readout errors are not included.

\emph{Solve.} With a fixed orthonormal $Q\in\mathbb R^{63\times62}$ spanning the complement of $\mathbf q$, we diagonalize $B=Q^{\mathsf T}\operatorname{sym}(\widehat{\metric}^{\textrm{FS}})Q=O\operatorname{diag}(\boldsymbol\lambda)O^{\mathsf T}$ and set
\begin{equation}
\mathbf v=QO\operatorname{diag}\!\big[\max(\lambda_{k},\lambda_{\rm floor})^{-1}\big]O^{\mathsf T}Q^{\mathsf T}\mclvector,
\qquad
\dot\thetabf=\mathbf v-\mathbf q\,(\mathbf a^{\mathsf T}\mathbf v),
\qquad \lambda_{\rm floor}=10^{-3}.
\label{eq:fs_floor_solve}
\end{equation}
The horizontal lift uses the analytical connection $\mathbf a$, and $\mclvector$ is exact.
The floor is an absolute spectral floor chosen before any sampled run, not a ridge that depends on $S$.

\emph{Integration and energy correction.} Every budget runs the same fixed-step algorithm as the analytical run: homogeneous \rk stages, normalization after every step, and one bounded correction attempt per step toward $\energy_{0}=75$ (Table~\ref{tab:metric_settings}).
If the root search returns a finite non-accepted result, the normalized unprojected state is kept and the rejection recorded, without retries. Non-finite values and failed numerical checks would end a trajectory, which did not happen.
A velocity-size check, $\delta t\,\|\dot{\vecx}\|>0.5$, is recorded as a warning and does not stop the run.
At $S=10^{4}$, $794$--$796$ of the $800$ corrections per seed returned \texttt{target\_unreachable\_within\_displacement}: the root was not bracketed within the cap, which does not prove that no root exists along the curved segment.

\emph{Controls.} The exact Fubini--Study metric with the same floor and the unfloored exact metric give identical trajectories, because the smallest exact quotient eigenvalue along the recorded path, $1.0127\times10^{-3}$, stays above $\lambda_{\rm floor}$. Their amplitude velocity equals that of the analytical metric, although the matrices differ, and the analytical curve is the \eprk integrator, not exact evolution. The trajectories at $S=10^{5}$ and $10^{6}$ and the controls were computed with an earlier version of the code than the $S=10^{4}$ runs. The active code branches were not recorded, so this is a disclosed provenance difference.

\input{tables/metric_settings.tex}

\subsection{Stability under vector and metric errors}
\label{app:stability}

We next bound the propagation of errors in the measured vector and an estimated metric. The bounds are general and do not depend on the estimator of App.~\ref{app:metric_control}.
The argument begins with a general invertible coordinate metric and then specializes to the diagonal round metric.

\paragraph*{General bounds.}

Write the round-metric equation of motion as $\metric(\thetabf)\dot{\thetabf}=\mclvector(\thetabf)$, with $\mathbf f=\dot\thetabf=\metric^{-1}\mclvector$, and compare it with the perturbed systems
\begin{equation}
\metric\,\dot{\thetabf}_1=\mclvector+\Delta\mclvector,
\qquad
(\metric+\Delta\metric)\,\dot{\thetabf}_{2}=\mclvector+\Delta\mclvector,
\end{equation}
started from the same point, with entrywise errors $|\Delta V_i|\leq\epsilon_V$ and $|\Delta g_{ij}|\leq\epsilon_g$.
The first system is our protocol, with an analytical metric and a sampled vector, and the second also estimates the metric.
All bounds below hold uniformly on a common convex coordinate domain containing the compared trajectories for $0\leq t\leq T$. On this domain assume $\sigma_{\min}(\metric)\geq g_{\min}>0$, $\|\mathbf f\|\leq v_{\max}$, and $M\epsilon_g<g_{\min}$, and assume that the compared solutions exist there.
Subtracting $\metric\mathbf f=\mclvector$ gives the exact identity
\begin{equation}
\mathbf f_{2}-\mathbf f=(\metric+\Delta\metric)^{-1}\left(\Delta\mclvector-\Delta\metric\,\mathbf f\right),
\label{eq:field_error_identity}
\end{equation}
and with $\|\Delta\mclvector\|\leq\sqrt M\epsilon_V$, $\|\Delta\metric\|\leq M\epsilon_g$, and Weyl's inequality,
\begin{equation}
\|\mathbf f_1-\mathbf f\|\leq\eta_1=\frac{\sqrt M\epsilon_V}{g_{\min}},
\qquad
\|\mathbf f_{2}-\mathbf f\|\leq\eta_{2}=\frac{\sqrt M\epsilon_V+M\epsilon_g v_{\max}}{g_{\min}-M\epsilon_g}\geq\eta_1 .
\label{eq:field_error_bounds}
\end{equation}
If $\mathbf f$ obeys on this domain the one-sided Lipschitz condition $\langle\thetabf-\thetabf',\mathbf f(\thetabf)-\mathbf f(\thetabf')\rangle\leq\ell\|\thetabf-\thetabf'\|^{2}$, a Gr\"onwall argument gives $\|\thetabf_i(t)-\thetabf(t)\|\leq\eta_i\Phi_{\ell}(t)$ with $\Phi_{\ell}(t)=(e^{\ell t}-1)/\ell$, and $\Phi_{0}(t)=t$.
These are bounds for continuous coordinate equations on such a domain, not an error bound for the complete discrete, chart-switching, energy-corrected algorithm. For random measurement errors they hold on the event that the entrywise bounds are met. The singular Fubini--Study matrix does not satisfy the singular-value assumption, so the bounds apply to an invertible coordinate metric or to a specified reduced system.

Equation~\eqref{eq:field_error_identity} separates the two error sources.
Vector errors enter additively, whereas metric errors enter multiplied by $\mathbf f$ itself, so they grow with $\|\mathbf f\|$, a coordinate-dependent quantity rather than the physical speed of the state, and they also erode the invertibility margin $g_{\min}-M\epsilon_g$.

For a dense metric, the sufficient worst-case condition $M\epsilon_g<g_{\min}$ guarantees that the estimated matrix remains invertible.
It is not a necessary per-entry threshold, and failure of the condition does not by itself imply that regularization is required.
An analytical metric sets $\Delta\metric=0$ and removes this source of inverse sensitivity, leaving the additive vector error in the stated bound.

\paragraph*{Diagonal metric in amplitude space: a structure-aware alternative.}

If, instead of the full Fubini--Study matrix of App.~\ref{app:metric_control}, only the diagonal weights of the round metric are sampled in the computational basis, the metric and its estimate are both diagonal.
With $g_j>0$, relative errors $r_{j}=\Delta g_{j}/g_{j}$ satisfying $1+r_j>0$, and all quantities evaluated at the same state, Eq.~\eqref{eq:field_error_identity} holds component by component, and $\dot{\vecx}=\mathbf J\dot{\thetabf}$, with $\mathbf J=\Rmap(\mathsf D)$, changes by
\begin{equation}
\delta\dot{\vecx}=\sum_{j}\left[\frac{\Delta V_{j}}{g_{j}+\Delta g_{j}}-\frac{r_{j}}{1+r_{j}}\,\dot{\theta}_{j}\right]\partial_{j}\vecx .
\end{equation}
The derivative vectors $\partial_{j}\vecx$ are orthogonal in the real inner product, with $\|\partial_{j}\vecx\|^{2}=g_{j}$. For vector errors alone, $\Delta\metric=0$, this gives
\begin{equation}
\|\delta\dot{\vecx}_{V}\|^{2}=\sum_{j}\frac{(\Delta V_{j})^{2}}{g_{j}}.
\end{equation}
For metric errors alone, $\Delta\mclvector=0$, it gives
\begin{equation}
\|\delta\dot{\vecx}_{g}\|^{2}=\sum_{j}\Big(\frac{r_{j}}{1+r_{j}}\Big)^{2}g_{j}\dot{\theta}_{j}^{2}\leq\rho^{2}\|\dot{\vecx}\|^{2},\qquad\rho=\max_{j}\Big|\frac{r_{j}}{1+r_{j}}\Big|.
\label{eq:diagonal_metric_error}
\end{equation}
For the exact, fully expressive horizontal velocity $\dot\vecx=\Rmap\big(-i(H-\energy_{\psi})\vecc\big)$, one has $\|\dot{\vecx}\|=\|\dot{\vecc}\|=\Delta\energy_{\psi}$, the energy standard deviation. This identity does not hold for sampled or regularized velocities. When both errors are present, the cross terms do not vanish, because both errors act along the same derivative directions, and the triangle inequality gives $\|\delta\dot{\vecx}\|\leq\big[\sum_{j}(\Delta V_{j})^{2}/\{g_{j}(1+r_{j})^{2}\}\big]^{1/2}+\rho\|\dot{\vecx}\|$. Small weights amplify a fixed absolute vector error. Metric sensitivity also depends on the relative weight error and on the distribution of the exact tangent velocity, so it is not determined by the weight alone.

Consider one weight $g=g_j$ estimated as a binomial proportion, $\widehat g=K/S$ with $K\sim\mathrm{Binomial}(S,g)$. Its relative error has standard deviation $\sqrt{(1-g)/(Sg)}$. A raw reciprocal is undefined for $K=0$, which has probability $(1-g)^{S}>0$ for $0<g<1$, so a zero-count rule is required. In the concentrated regime $Sg\gg1$, and provided this rule does not change the leading local expansion, the delta-method bias of the reciprocal is $\operatorname{Var}(\widehat g)/g^{3}=(1-g)/(Sg^{2})$ in absolute terms and $(1-g)/(Sg)$ relative to $1/g$. For fixed dimension and fixed positive weights in this regime, the fluctuating part of the velocity error then scales as $S^{-1/2}$ and its bias as $S^{-1}$, with constants that depend on the weights and estimator variances. A fixed floor that remains active changes this bias. This diagonal illustration is not the full Fubini--Study estimator of Sec.~\ref{sec:metric_control}.

\section{Circuit resources}
\label{app:depth_model}

The binary state-preparation circuit for 31 bosons has 35 gates and 63 parameters, and after transpilation with the \texttt{Qibo} transpiler it has 632 CNOTs, 931 single-qubit gates, and depth 927 (1152 without single-qubit fusion).
For $255$ bosons it has $511$ parameters, and after transpilation $14466$ CNOTs, $20275$ single-qubit gates, and depth $20175$ ($23664$ without fusion).
Every lowered circuit with at most 12 qubits was checked against its original, 38 circuits for $31$ bosons and $263$ for $255$ bosons, and the prepared states agree with fidelity at least $1-10^{-12}$ (largest infidelity $5.1\times10^{-13}$). The check verifies the transpilation, not a target amplitude vector, and the 16-qubit Fermi--Hubbard circuits were not checked.
Since the transpiler needs no dense unitaries, it also handles the 16-qubit state-preparation circuits of the Fermi--Hubbard lattice.

The depth curves use the grouped measurement protocol of the finite-shot study.
After excluding the $d$ analytically known phase-derivative energies, a \mclvector or gradient batch measures $3d-1$ state energies, each a full state preparation followed by the basis change of each qubit-wise-commuting group of $H$, formed by first-fit grouping of its Pauli terms~\cite{Verteletskyi2020}.
For $255$ bosons, the 604 Pauli terms form 192 groups, so that a batch contains $767\times192=147264$ settings, and for 31 bosons the 58 terms form 24 groups, so that a batch contains $95\times24=2280$ settings.
Since every basis change is a layer of single-qubit gates that fuses with the last layer of the state-preparation circuit, every setting has the state-preparation depth, or one more layer, and compilation gives batch depths $D_V=D_{\nabla\energy}=2.97\times10^9$ and $D_E=3.87\times10^{6}$ for a scalar energy for $255$ bosons, and $D_V=D_{\nabla\energy}=2115650$ and $D_E=22270$ for 31 bosons, with settings of depth 20175 and 927--928, respectively.
We evaluate the bases for the Hamiltonian in the unrotated frame ($U_{c}=\identity$). In the other charts they differ by single-qubit Clifford gates, which change the depth of a setting by at most one layer.
Measuring every Pauli term separately would need $767\times604=463268$ settings per batch for $255$ bosons and raise the summed \eprk depth 3.1-fold, to $1.80\times10^{15}$ at $t=150$.
All depths are those of the recorded runs, without the same-state reuse of Sec.~\ref{sec:V_estimation}. This depth model covers the Bose--Hubbard charts, whose frame changes are single-qubit Clifford layers, and is not applied to the Fermi--Hubbard frames.

\input{tables/depth_reconciliation.tex}

The scalar energies of Table~\ref{tab:depth_reconciliation} are those of App.~\ref{app:eprk_details}, and the energy inside each \mclvector and gradient batch is not counted twice.
A \pvqd loss call is one compute--uncompute circuit, which prepares $\ket{\psi(\thetabf_k)}$, applies one product-formula layer $U^{(2)}_{\delta t}$, and then the inverse state-preparation circuit at the trial parameters $\thetabf$. The probability of the all-zero outcome is the fidelity $|\braket{\psi(\thetabf)|\tau_{k+1}}|^{2}$, so no ancilla or Hadamard test is needed.
A gradient call uses the auxiliary-state construction of our \mclvector estimator with the fidelity in place of the energy, that is, $2M+1$ overlap circuits whose uncompute part is the inverse of the circuit that prepares $\ket{\psi}$ (one circuit), one of the $M$ superpositions of $\ket{\psi}$ with a derivative state, or one of the $M$ derivative states (through the inverse of the circuit suffix from the differentiated gate on).
For \egtcg we count every loss and every gradient that the optimizer evaluates, including all trials of the Wolfe search and the gradients needed for its curvature test, on average 66 losses and 6 gradients per step for 31 bosons and 93 and 8 for $255$ bosons.
The batch depths are 54313 per loss call and $5.22\times10^7$ per gradient call for $255$ bosons, and 2622 and 314708 for 31 bosons, so the summed depths are $2.0\times10^{13}$ and $1.65\times10^9$ for \egtcg and $5.0\times10^{14}$ and $5.08\times10^{10}$ for \adam.
The \rktheta accumulates $5.70\times10^{14}$ and $6.77\times10^{9}$.
The direct Trotter depth counts a single preparation to the requested time and reaches $6.7\times10^{8}$ at $t=150$ for $255$ bosons and $6.1 \times 10^{5}$ at $t=20$ for 31 bosons.

\subsection{Auxiliary-state energies and Hadamard tests}
\label{app:estimator_comparison}

A Hadamard test prepares $\ket{\Omega_{j}}=(\ket{0}\ket{\varphi_{j}}+\ket{1}\ket{\psi})/\sqrt2$ and measures $Y\otimes P_{r}$ to obtain $\Im\bra{\varphi_{j}}P_{r}\ket{\psi}$.
Table~\ref{tab:shot_estimator_depth} compares this circuit with the auxiliary-state preparation for one representative grouped setting.

\input{tables/shot_estimator_depth.tex}

\section{Sequence of \rk variants}
\label{app:ladder}

\begin{figure*}[!t]
    \centering
    \includegraphics[width=\linewidth]{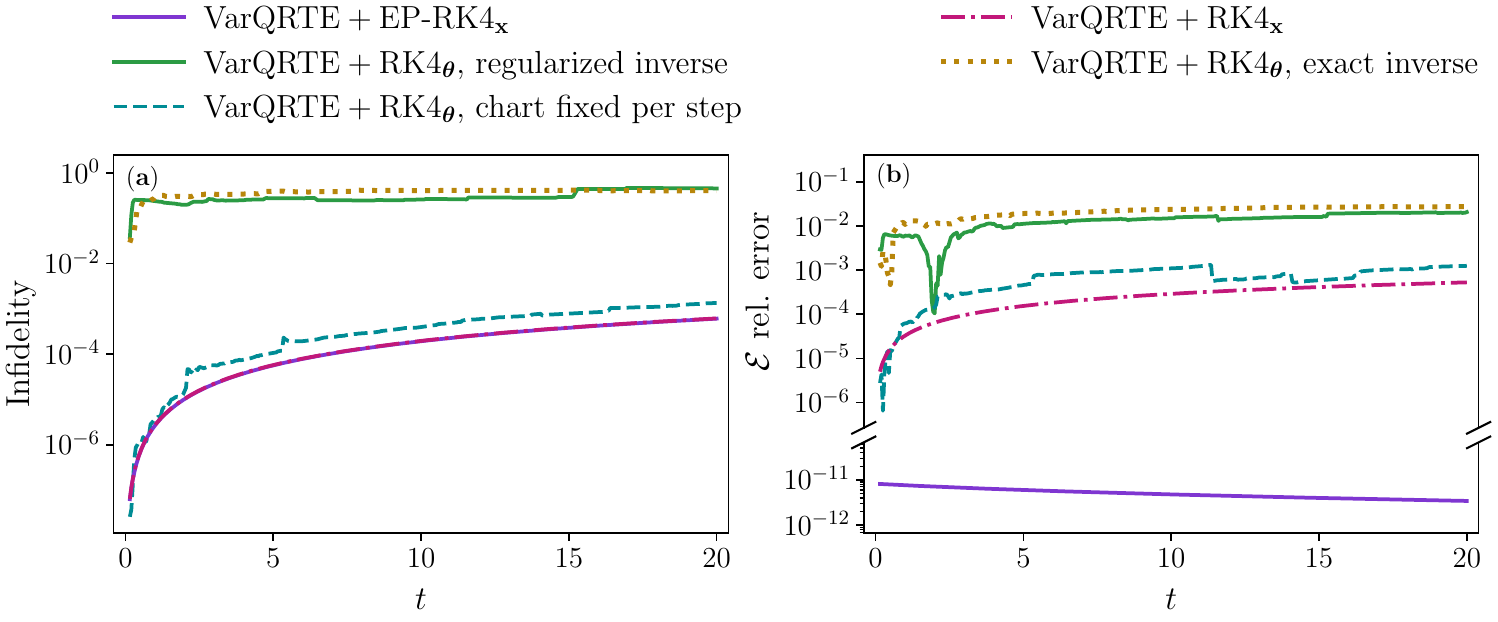}
    \caption{
    \textbf{Sequence of \rk variants with the same Hamiltonian and time step.} All variants use ideal estimates from the same estimator framework, and the regularized variant uses the unshifted driving terms $\mclvector^{(0)}$ (see below). Here ``exact inverse'' denotes unregularized diagonal division in floating-point arithmetic, not a mathematically defined inverse at the singular initial coordinates. The initially empty amplitudes acquire metric weights of about $3.75\times10^{-33}$ from the round-off of $\cos(\pi/2)$, so their parameter velocities are ratios of round-off quantities.
    \textbf{(a)} Infidelity and \textbf{(b)} relative energy drift for $N=31$ bosons with $\delta t=0.025$ and 3200 evaluations of \mclvector in every case.
    The variants are \rk on the parameters in the fixed computational-basis representation (\varqrte+\rktheta) with a regularized (green) or exact (gold, dotted) inverse metric, \rk on the parameters in a chart fixed for each step (teal, dashed), \rk on the amplitudes with normalization (\varqrte+\rkx, magenta, dash-dotted), and \eprk, which adds the energy projection (purple).
    \varqrte+\rkx is drawn over \eprk, since their infidelities coincide.
    For a junction with $J/h=100$~Hz, $t=20$ corresponds to about $32$~ms.
Display conventions as in Sec.~\ref{sec:dynamics}.
    }
    \label{fig:integrator_ladder}
\end{figure*}

Figure~\ref{fig:integrator_ladder} adds the elements of \eprk one at a time, with $\delta t=0.025$ and 3200 evaluations of \mclvector in every case.
The initial state, a computational-basis state, lies on a coordinate singularity,
where most metric entries vanish.
Confined to that chart, \rk fails with either inverse metric, reaching maximum infidelities of $0.47$ with the regularized inverse and $0.42$ with unregularized diagonal division. Because these trajectories are ill-conditioned, only the failure is meaningful, not the precise values.
Changing the step by $\pm10^{-14}$ or $\pm2\times10^{-14}$ moves the maximum infidelity of the regularized update from $0.47$ to values between $0.25$ and $0.41$.
Choosing an admissible chart at the start of every step lowers the infidelity to $1.35\times10^{-3}$, and integrating the amplitudes, so that the chart can also change between stages, lowers it further to $6.18\times10^{-4}$.
The energy projection leaves the maximum infidelity nearly unchanged but holds the absolute drift within $\tau_{\energy}$, compared with an absolute drift of $3.95\times10^{-2}$ (relative drift $5.27\times10^{-4}$, the quantity plotted in Fig.~\ref{fig:integrator_ladder}(b)) without it.

The variants differ as follows.
The variant labelled exact inverse keeps the fixed computational-basis representation and divides the shifted $V_{j}$ by $g_{jj}$ in floating point, without Tikhonov regularization and with the configured admissibility thresholds set to a minimum allowed weight of $0$ and no upper condition-number bound ($\texttt{metric\_min}=0$, $\texttt{condition\_max}=\infty$). These are settings, not measured values. The realized floating-point minimum weight is positive, about $3.75\times10^{-33}$, with a condition number of about $2.7\times10^{32}$ (see below), the chart-fixed variant represents the state at the start of each step and evaluates all four stages in that chart, and \varqrte+\rkx is Algorithm~\ref{alg:eprk} without the projection.
Before the first step of \rktheta, the phase of a zero initial complex amplitude is set to $\arg[(-iH\vecc_{0})_{j}]$, with $\vecc_{0}=\Rmap^{-1}(\vecx_{0})$, when that component exceeds $10^{-14}$ in modulus, and other zero-amplitude phases keep the convention of the parameter computation, so the physical state is unchanged.
This phase choice does not remove the vanishing metric weights. All modulus angles equal $\pi/2$, and $\cos(\pi/2)$ evaluates to $6.1\times10^{-17}$, so the empty amplitudes carry phase weights of about $3.75\times10^{-33}$ and the condition number is about $2.7\times10^{32}$. Their parameter velocities are finite but depend on round-off, and no zero-count branch or analytic limit is involved. One output step of the archived implementation reproduces the recorded state to an absolute tolerance of $10^{-12}$.
The regularized pseudoinverse acts at every stage, most strongly near coordinate singularities.
The regularized variant uses the unshifted driving terms $\mclvector^{(0)}=\mclvector-\energy_{\psi}\mathbf a$. Where the metric is invertible, replacing the shifted driving terms by the unshifted ones changes $\dot\thetabf$ only by a multiple of the global-phase direction $\mathbf q$, because $\metric^{-1}\mathbf a=\mathbf q$, whereas with the regularized inverse it does not. The fixed-chart results are consistent with coordinate ill-conditioning, but the unregularized division at the singular initial state is not a well-defined exact-inverse control. The improvements obtained with chart selection at each step and then with stagewise chart selection provide positive evidence for the benefit of these choices in this benchmark, not a proof about all parameter-space integrators.

\section{Implementation of \eprk}
\label{app:eprk_details}

\paragraph*{Stages.}

With $\dot{\vecx}(\vecx)$ the right-hand side of Eq.~\eqref{eq:equation_of_motion_x} at a normalized state $\vecx$ and the unnormalized vectors $\mathbf z_{2}=\vecx_{n}+\tfrac{\delta t}2\veck_1$, $\mathbf z_3=\vecx_{n}+\tfrac{\delta t}2\veck_{2}$, $\mathbf z_4=\vecx_{n}+\delta t\,\veck_3$, the \rk step of Eq.~\eqref{eq:state_rk4} is
\begin{align}
 \veck_1&=\dot{\vecx}(\vecx_{n}),\qquad
 \veck_{i}=\|\mathbf z_{i}\|\,\dot{\vecx}(\mathbf z_{i}/\|\mathbf z_{i}\|)\quad(i=2,3,4),\notag\\
 \vecy_{n+1}&=\vecx_{n}+\tfrac{\delta t}6(\veck_1+2\veck_{2}+2\veck_3+\veck_4).
 \label{eq:rk4_full}
\end{align}
Since the ideal horizontal Schr{\"o}dinger velocity is homogeneous of degree one, $\veck_i$ is its value at $\mathbf z_i$.
Algorithm~\ref{alg:field} lists one evaluation of $\dot\vecx$.
We verified fourth-order convergence for 31 bosons, where successive halvings of the step from $0.0125$ to $0.0016$ reduce the phase-aligned state error $\min_\phi\|\vecc_{\rm ex}(1)-e^{i\phi}\vecc(1)\|$ by factors of 15.97, 16.00, and 16.00, so that the infidelity, quadratic in this error, falls by about 256.

\begin{algorithm}[!t]
\caption{Amplitude velocity from auxiliary-state energies}
\label{alg:field}
\begin{algorithmic}[1]
\Require Normalized real coordinates $\vecx\in\sphere^{2d-1}$, Hamiltonian $H$, an energy estimator
\Ensure $\dot{\vecx}(\vecx)$ of Eq.~\eqref{eq:equation_of_motion_x}
\State Represent $\vecc=\Rmap^{-1}(\vecx)$ in an admissible chart $c$: $\vecc=U_c\boldsymbol{\psi}(\thetabf)$
\State Set $H_c=U_c^{\dagger} H U_c$ and compute $g_{j}$ and $a_{j}$ analytically
\State Estimate $\energy_{\psi}=\bra{\psi} H_c\ket{\psi}$
\For{$j=1,\ldots,M$}
  \State Prepare $\ket{\chi_{j}}$ from Eq.~\eqref{eq:normalized_auxiliary} and estimate $\energy_{\chi_{j}}$
  \If{$\theta_{j}$ is a phase coordinate}
    \State Obtain $\energy_{\varphi_{j}}$ from the diagonal entry of $H_c$
  \Else
    \State Prepare $\ket{\varphi_{j}}$ and estimate $\energy_{\varphi_{j}}$
  \EndIf
  \State Compute $V_{j}^{(0)}$ from Eq.~\eqref{eq:gradient_hardware} and set $v_{j}=(V_{j}^{(0)}+\energy_{\psi} a_{j})/g_{j}$
\EndFor
\State \Return $\dot{\vecx}(\vecx)=\Rmap(U_c\mathsf D_c\mathbf v)=\mathbf J\mathbf v$, where $\mathsf D_c=\partial\boldsymbol{\psi}/\partial\thetabf$, so that $\mathbf{J}=\Rmap(U_c\mathsf D_c)$
\end{algorithmic}
\end{algorithm}

\paragraph*{Energy projection.}

If a normalized step result $\tilde\vecx$ fails the energy test, we measure the coordinate gradient, Eq.~\eqref{eq:energy_gradient_estimator}, in its chart and obtain the sphere gradient $\boldsymbol\eta_E$, the unit direction $\hat{\mathbf n}$, and the energy along the geodesic,
\begin{equation}
 \boldsymbol\eta_E=\Rmap\big(U_c\mathsf D_c\metric_c^{-1}\nabla_{\thetabf}\energy\big),
 \qquad \hat{\mathbf n}=\frac{\boldsymbol\eta_E}{\|\boldsymbol\eta_E\|},
 \qquad
 f(s)=\energy[\operatorname{Exp}_{\tilde\vecx}(s\hat{\mathbf n})]-\energy_{0},
 \qquad
 \operatorname{Exp}_{\vecx}(\vecv)=\cos\|\vecv\|\,\vecx+\frac{\sin\|\vecv\|}{\|\vecv\|}\vecv,
\label{eq:energy_root}
\end{equation}
where $\operatorname{Exp}$ is the sphere exponential map~\cite{Absil2008}, applied to the real unit vector $\tilde\vecx$ and a real tangent vector $\vecv$.
We bracket the root between $0$ and $b=-\operatorname{sgn}[f(0)]s_{\max}$, with $s_{\max}=0.05$, and start from the linearized root $-f(0)/\|\boldsymbol\eta_E\|$, clipped to the bracket.
If this trial misses the tolerance, a bracketed secant (false-position) iteration follows, with bisection whenever a proposal is not strictly inside the bracket, and at most 12 trial energies are evaluated, the linearized trial included. In sampled runs the residual is the estimated trial energy minus the fixed sampled reference $\widehat\energy_{0}$, and acceptance uses the statistical tolerance and the central-80\% bracket safeguard of Sec.~\ref{sec:shots_methods}. It does not certify equality to the exact initial energy.
A stationary gradient, a missing sign change, a failure to converge, or an inadmissible result ends the attempt, in which case the unprojected state is kept and the failure is counted.

Table~\ref{tab:rk_settings} lists all settings.

\input{tables/rk_settings.tex}

\paragraph*{Work counts.}

For 31 bosons, the \eprk trajectory makes 800 steps with 3200 {evaluations of \mclvector}, and the projection was triggered at 400 of them without a single failure.
Each projection used one energy gradient, the boundary probe $f(b)$, and the linearized trial, which always met the tolerance, so the secant refinement was never needed. Together with the energy check at every step, this gives $800+2\times400=1600$ scalar energies beyond those inside vector and gradient batches.
In this recorded trajectory the projection was triggered at every second step. The recorded maximum drift on the output grid is $6.1\times10^{-10}$, and the drift between output times stays below $\tau_{\energy}$.
With $255$ bosons, where $\delta t$ is 8 times smaller and $\tau_{\energy}$ is 8.5 times larger, the energy error accumulates to $\tau_{\energy}$ at only 8 of the 48000 steps up to $t=150$, and the 48016 scalar energies of Table~\ref{tab:circuit_resource_summary} are the 48000 checks plus two energies per projection.

\end{document}

%% file: tables/circuit_resource_summary.tex
\begin{table}[!t]
    \centering
    \small
    \setlength{\tabcolsep}{\circuitresourcetabcolsep}
    \renewcommand{\arraystretch}{1.13}
\setlength{\tabcolsep}{3pt}%
\begin{tabular}{@{}lrrr@{}}
\hline\hline
Method & \begin{tabular}[b]{@{}r@{}}$\mclvector$ or\\ $\nabla\loss$ evals.\end{tabular} & Depth $(\times10^{4})$ & Max $I$ \\
\hline
$\eprk$ & $1.92\times10^{5}$ & $2.02$ & $2.73\times10^{-5}$ \\
$\varqrte+\rktheta$ & $1.92\times10^{5}$ & $2.02$ & $9.47\times10^{-1}$ \\
$\pvqd+\egtcg$ & $3.84\times10^{5}$ & $3.43$--$5.43$ & $9.99\times10^{-1}$ \\
Trotter (2nd order) & -- & $1.40$ & $9.99\times10^{-1}$ \\
\hline\hline
\end{tabular}
    \caption{
        \textbf{Algorithmic calls, compiled circuit depths, and accuracy for $N=255$ bosons.}
        Counts cover $48000$ steps of $\delta t = 0.05 / 16$ to $t=150$, with ideal expectation values for every method.
        The second column reports complete estimates of \mclvector for \varqrte and loss-gradient evaluations for \pvqd.
        In addition, \eprk uses 8 energy gradients and 48016 scalar energy estimates: one check per step and two estimates per projection. The implementation ledger counts 48024, because it also includes the 8 energies evaluated inside the gradient batches.
        Same-state reuse of scalar energies (Sec.~\ref{sec:V_estimation}) would avoid 47999 state energies of \mclvector batches and 8 of gradient batches, lowering the relative energy overhead of the correction from $0.037\%$ to $0.0042\%$. This is an accounting estimate, and all counts and depths are those of the recorded run.
        Under the grouped protocol, each \varqrte \mclvector or energy-gradient batch measures its $3d-1=767$ state energies in 192 qubit-wise-commuting groups, giving 147264 settings per batch.
        Depth ranges refer to individual circuits of a \mclvector batch for \varqrte and loss-gradient circuits for \pvqd. The Trotter entry is the depth of one second-order layer.
        Circuits are compiled to single-qubit gates and CNOTs with the \texttt{Qibo} transpiler~\cite{Efthymiou2022, QiboZenodo}.
    }
\label{tab:circuit_resource_summary}
\end{table}

%% file: tables/pvqd_optimizer_counts.tex
\begin{table}[!t]
    \centering
    \setlength{\tabcolsep}{5pt}
\begin{tabular}{@{}lrrrr@{}}
\hline\hline
Optimizer & Epochs & Direct loss calls & Max. projection loss & Max. infidelity \\
\hline
\egtcg & $4.80\times10^{3}$ & $5.28\times10^{4}$ & $6.70\times10^{-10}$ & $3.67\times10^{-1}$ \\
\adam & $1.60\times10^{5}$ & $1.61\times10^{5}$ & $2.21\times10^{-3}$ & $6.00\times10^{-1}$ \\
\hline\hline
\end{tabular}
    \caption{
    \textbf{Projection-optimizer counts for the second-order target.}
    For $N=31$ bosons with $\delta t=0.025$, that is, 800 steps.
    Direct loss calls include all Wolfe trials of \egtcg, and gradient evaluations enter the depth totals of App.~\ref{app:depth_model}.
    Ratios of epochs and loss calls are not ratios of shot cost.
    }
    \label{tab:pvqd_optimizer_counts}
\end{table}

%% file: tables/half_life.tex
\begin{table}[h]
\centering\small
\setlength{\tabcolsep}{6pt}
\begin{tabular}{@{}lcccc@{}}
\hline\hline
 & \multicolumn{2}{c}{Two-mode Bose--Hubbard, Eq.~\eqref{eq:bose_hubbard}} & \multicolumn{2}{c}{Fermi--Hubbard, Eq.~\eqref{eq:fh_hamiltonian}} \\
 & \multicolumn{2}{c}{($N=255$, $d=256$, $\delta t=0.05/16$)} & \multicolumn{2}{c}{($2\times4$ lattice, $d=12870$, $\delta t=0.025$)} \\
Method & $t_{1/2}$ & $t_{1/2}/(2\pi\nu_{B})$ & $t_{1/2}$ & $t_{1/2}/(2\pi\nu_{F})$ \\
\hline
\varqrte+\eprk & $8.96374\times10^{5}$ & $1.43\times10^{3}$~s & $1.58594\times10^{5}$ & $252$~s \\
\varqrte+\rkx (ablation) & $1.19734\times10^{6}$ & $1.91\times10^{3}$~s & $8.13004\times10^{5}$ & $1.29\times10^{3}$~s \\
2nd-order Trotter & $11.009$ & $17.5$~ms & $684.37$ & $1.09$~s \\
\pvqd+\egtcg & $10.993$ & $17.5$~ms & $681.18$ & $1.08$~s \\
\rktheta & $64.227$ & $102$~ms & $0.455$ & $0.724$~ms \\
\hline\hline
\end{tabular}
\caption{\textbf{Observed half-fidelity times} in the dimensionless time $t$ of the simulations ($J=1$ and $t_{\rm h}=1$), with ideal expectation values, and their illustrative conversion to seconds for $\nu_{B}=\nu_{F}=100$~Hz. Converted values scale as $100~{\rm Hz}/\nu$. Each value is a linearly interpolated estimate between the first stored sample with $I\geq1/2$ and its predecessor on the output grid of spacing $0.05$. Relative to the longest-lived competing method, \rktheta for the bosons and second-order Trotter evolution for the fermions, the \eprk times are larger by factors of $1.40\times10^{4}$ and $232$.}
\label{tab:half_life}
\end{table}

%% file: tables/hubbard_cost.tex
\begin{table*}[!t]
\centering\small
\setlength{\tabcolsep}{4pt}
\begin{tabular}{@{}lrrrrrrrr@{}}
\hline\hline
 Lattice & Qubits & $d$ & $M$ & Groups & Energies ($3d-1$) & Dense $\metric,\mclvector$ entries & Ratio & Preparation CNOTs \\
\hline
2$\times$4 & 16 & 12870 & 25739 & 4 & 38{,}609 & $3.31\times10^{8}$ & $8581$ & $2.71\times10^{6}$ \\
\hline\hline
\end{tabular}
\caption{\textbf{Measurement and preparation cost per estimate of \mclvector for the $2\times4$ Fermi--Hubbard lattice.} With $M=2d-1$, ``Energies'' counts the state energies of one vector, ``Dense'' counts the $M(M+1)/2+M$ metric and vector entries, and ``Ratio'' is their quotient. Preparation CNOTs refer to preparing an arbitrary state of the sector. Groups refer to the bare Hamiltonian. The frame, routing, and native-gate cost of the number-conserving frames was not benchmarked, and the counts are expectation values, not settings or shots.}
\label{tab:hubbard_cost}
\end{table*}

%% file: tables/shot_projection_ablation.tex
\begin{table}[!t]
\centering\small
\setlength{\tabcolsep}{3pt}
\begin{tabular}{@{}rcccccc@{}}
\hline\hline
$S$ & $\bar I$ with EP & $\bar I$ without & $D$ [95\%] & max.\ rel.\ $\delta\energy$ with / without & extra shots, recorded & with reuse \\
\hline
$10^{4}$ & $0.689$ & $0.817$ & $0.128$ $[0.0814,0.18]$ & $0.0125$ / $0.213$ & $2.27\%$ & $1.99\%$ \\
$10^{5}$ & $0.174$ & $0.200$ & $0.0263$ $[0.00154,0.0527]$ & $0.00344$ / $0.0423$ & $1.53\%$ & $1.25\%$ \\
$10^{6}$ & $0.0307$ & $0.033$ & $0.0023$ $[-0.00251,0.00764]$ & $0.00107$ / $0.00781$ & $1.50\%$ & $1.22\%$ \\
\hline\hline
\end{tabular}
\caption{\textbf{Energy correction under sampling ($N=31$, $t\leq300$).} Means over ten seed-paired trajectories per budget. $D$ is the mean paired difference of $\bar I$ (without minus with correction) with its 95\% bootstrap interval. The energy error is the mean over seeds of the per-run maximum over $t\leq300$, against $\energy_{0}=75$. Extra shots are the additional evolution shots of the correction relative to the \mclvector shots of the uncorrected arm, $4.56\times10^{6}$ state energies per trajectory, each measured with $S$ shots in each group. They include the reference-energy estimate, the energy checks, the gradients, and the root trials, and the diagnostic readout of observables is excluded from both arms. The reuse column is an accounting estimate for the same trajectories, in which same-state scalar energies are not estimated twice (Sec.~\ref{sec:V_estimation}), and it was not simulated.}
\label{tab:shot_projection_ablation}
\end{table}

%% file: tables/shot_budget_resources.tex
\begin{table}[!t]
\centering
\small
\setlength{\tabcolsep}{5pt}
\begin{tabular}{@{}rrrrr@{}}
\hline\hline
$S$ & Mean $I(\psi_r,\psi_{\rm ex})$ & Mean $I(\psi_r,\psi_{\rm ref})$ & Mean $|\delta\energy(10)|$ & Median total shots \\
\hline
$10^{4}$ & $1.46\times10^{-1}$ & $1.46\times10^{-1}$ & $2.28\times10^{-1}$ & $3.72\times10^{10}$ \\
$10^{5}$ & $1.93\times10^{-2}$ & $1.90\times10^{-2}$ & $6.22\times10^{-2}$ & $3.72\times10^{11}$ \\
$10^{6}$ & $2.11\times10^{-3}$ & $1.89\times10^{-3}$ & $1.54\times10^{-2}$ & $3.71\times10^{12}$ \\
$10^{7}$ & $3.63\times10^{-4}$ & $1.57\times10^{-4}$ & $6.41\times10^{-3}$ & $3.71\times10^{13}$ \\
$10^{8}$ & $2.07\times10^{-4}$ & $1.71\times10^{-5}$ & $2.38\times10^{-3}$ & $3.71\times10^{14}$ \\
$10^{9}$ & $1.97\times10^{-4}$ & $1.84\times10^{-6}$ & $5.91\times10^{-4}$ & $3.72\times10^{15}$ \\
\hline\hline
\end{tabular}
\caption{\textbf{Shot-budget accounting at $t=10$.} $S$ is the number of shots per measurement group. Infidelities and final energy drifts are means over 20 replicas, computed against exact evolution ($\psi_{\rm ex}$) and against the ideal-expectation \eprk trajectory ($\psi_{\rm ref}$), and the total shots include all vector, energy-check, gradient, root-trial, and readout measurements of one trajectory.}
\label{tab:shot_budget_resources}
\end{table}

%% file: tables/metric_settings.tex
\begin{table}[!t]
\centering\small
\begin{tabular}{@{}p{0.30\columnwidth}p{0.64\columnwidth}@{}}
\hline\hline
Quantity & Setting \\
\hline
System & $N=31$, $d=32$, $M=63$, $J=1$, $\Lambda=2.5$ \\
Step and horizon & $\delta t=0.025$, $T=20$: 800 steps, 3200 stages, 401 outputs \\
Shots & $S\in\{10^{4},10^{5},10^{6}\}$ per block, 2268 blocks per stage, and 10 seeds per budget \\
Spectral floor & $\lambda_{\rm floor}=10^{-3}$ on the 62-dimensional gauge quotient \\
Chart admissibility & $\min_{j}g_{j}\geq10^{-10}$, $\max_{j}g_{j}/\min_{j}g_{j}\leq10^{10}$ \\
Energy correction & target $\energy_{0}=75$, tolerance $7.5\times10^{-5}$, and a secant root search with cap $0.05$, at most 12 iterations, stationary tolerance $10^{-12}$, bracket margin of 8 machine epsilons \\
Failed correction & keep the normalized unprojected state and record the rejection, without retry \\
Numerical checks & eigenpair residual, reconstruction, and backward error $\leq10^{-12}$, orthogonality $\leq10^{-11}$, solve residual $\leq10^{-8}$, horizontality and unit norm $\leq10^{-10}$, and processed condition number $\leq4\times10^{5}$ \\
\hline\hline
\end{tabular}
\caption{\textbf{Settings of the metric-only control.} The vector, energies, chart choice, and readout are exact, and only the metric is sampled. Unlike the closed-loop finite-shot study, the root search uses the default bracket margin, not the central-80\% rule.}
\label{tab:metric_settings}
\end{table}

%% file: tables/depth_reconciliation.tex
\begin{table}[!t]
\centering\small
\setlength{\tabcolsep}{4pt}
\begin{tabular}{@{}lrrrr@{}}
\hline\hline
& \multicolumn{2}{c}{$N=255$, $t\leq150$} & \multicolumn{2}{c}{$N=31$, $t\leq20$} \\
Task & Calls $K_a$ & Batch depth $D_a$ & Calls $K_a$ & Batch depth $D_a$ \\
\hline
$\mclvector$ batch & 192000 & 2971051200 & 3200 & 2115650 \\
Energy gradient & 8 & 2971051200 & 400 & 2115650 \\
Additional scalar energy & 48016 & 3873600 & 1600 & 22270 \\
\hline\hline
\end{tabular}
\caption{\textbf{Summed \eprk depth.} Grouped protocol of this appendix, for 255 bosons ($t\leq150$) and 31 bosons ($t\leq20$). Multiplying and summing the rows gives $5.71\times10^{14}$ at $t=150$ and $7.65\times10^{9}$ at $t=20$, respectively.}
\label{tab:depth_reconciliation}
\end{table}

%% file: tables/shot_estimator_depth.tex
\begin{table}[!t]
\centering
\small
\setlength{\tabcolsep}{5.0pt}\renewcommand{\arraystretch}{1.08}
\begin{tabular}{@{}lrrrr@{}}
\hline\hline
Estimator & Qubits & Depth & $1q$ gates & CNOTs \\
\hline
Auxiliary-state energies & $5$ & $928$ & $940$ & $632$ \\
Hadamard transitions & $6$ & $4305$ & $4529$ & $3064$ \\
\hline\hline
\end{tabular}
\caption{
\textbf{Coherent resources for a representative grouped vector setting.}
Both circuits use the qubit-wise-commuting basis of the $N=31$ Hamiltonian with the most $Y$ factors, chosen without regard to depth, and are compiled with the \texttt{Qibo} transpiler. Shots are excluded. The ratios quoted in Sec.~\ref{sec:V_estimation} use these counts. The table compares coherent resources only. Estimator variance and the shots needed for a fixed precision were not compared.
The Hadamard circuit adds an ancilla and a coherent branch.
}
\label{tab:shot_estimator_depth}
\end{table}

%% file: tables/rk_settings.tex
\begin{table}[!t]
\centering
\small
\begin{tabular}{@{}p{0.30\columnwidth}p{0.62\columnwidth}@{}}
\hline\hline
Quantity & Setting \\
\hline
Step & $\delta t=0.05/k$, smallest $k\geq1$ with $\delta tW\leq2$, applied to $N=31$, $\Lambda=2.5$ and to $N=255$, and shared by all methods of a benchmark \\
Resulting step & $0.025$ for $N=31$ ($W=75.3$), reused for the Fermi--Hubbard lattice ($\delta tW\approx0.65$), and $0.05/16$ for $N=255$ ($W=624$) \\
Estimates of \mclvector per step & 4, each in its own chart \\
Chart admissibility & $\min_{j}g_{j}\geq10^{-10}$, $\max_{j}g_{j}/\min_{j}g_{j}\leq10^{10}$ \\
Energy tolerance & $\tau_{\energy}=10^{-6}\max(1,|\energy_{0}|)$, or $\max[\tau_{\energy},2(\sigma_E^{2}+\sigma_0^{2})^{1/2}]$ when sampled \\
Projection cap and trial energies & $s_{\max}=0.05$ and at most 12 \\
Root refinement & secant, strictly inside the bracket, or within its central 80\% when sampled \\
Failed projection & keep the state and count the failure \\
\hline\hline
\end{tabular}
\caption{\textbf{\eprk settings.} $W$ is the spectral width of $H$ in the represented sector, and $\sigma_E$ and $\sigma_0$ are the standard errors of the trial and reference energies.
The chart-fixed and \varqrte+\rkx variants of App.~\ref{app:ladder} use the same {estimator of \mclvector}, chart thresholds, and step, but no projection.
The fixed-basis (\rktheta) variants are defined there.}
\label{tab:rk_settings}
\end{table}